\documentclass[aps,prl,reprint,superscriptaddress,longbibliography]{revtex4-2}
\usepackage[T1]{fontenc}   %
\usepackage{graphicx}      %
\usepackage{amsmath,amssymb}
\usepackage{bm}            %
\usepackage{xcolor}        %
\usepackage[normalem]{ulem} %
\usepackage{hyperref}
\usepackage{float} %
\usepackage{booktabs}

\begin{document}

\title{Modeling matrix-mediated cell assembly uncovers the interplay of shape and packing}

\author{Anupam Ghosh}
\email{anupamghosh121194@gmail.com}
\author{Ritesh Kumar Ahirwar}
\author{Sayantan Dutta}
\email{sayantan.dutta@iitb.ac.in}
\affiliation{Department of Chemical Engineering, Indian Institute of Technology Bombay, Mumbai, India 400076}

\date[]{}

\begin{abstract}
Contractile cells deform the extracellular matrix which in turn organizes the neighboring cells into chains and networks without  adhesion. Existing models either treat cells as force dipoles in an implicit elastic medium, or resolve cells and matrix in detail for few cells. We introduce
a model combining deformable, elongated, contractile cells with an explicit, discrete elastic matrix. We vary two geometric parameters: the packing fraction and the aspect ratio of the cells. Chain formation
depends non-monotonically on density. Crowding brings cells into contact and forms interconnected network, but overcrowding also traps them in their initial orientations. A Gay--Berne pair interaction reproduces the self-assembled
structures, but its range must change with density and aspect ratio suggesting a two body description may be insufficient to describe the self-assembly.
\end{abstract}

\maketitle

The collective organization of cells embedded in an extracellular
matrix (ECM) underlies embryonic development, wound healing,
angiogenesis, and the loss of tissue architecture in
cancer~\cite{discher2005tissue,Humphrey2014,friedl2009collective,wirtz2011physical,rubenstein2008role}.
Much of this organization is coordinated mechanically. Cells exert
traction forces on the matrix through focal
adhesions~\cite{balaban2001force,plotnikov2013guiding}. These forces
deform the matrix over distances many times the cell
size~\cite{Reinhart2008,Wang2001}. Neighboring cells sense and respond to
these deformations without direct contact or diffusible
signals~\cite{bischofs2003cell,lo2000cell,wang2014long}. This coupling is
thought to drive randomly seeded contractile cells to self-organize into
connected networks~\cite{Ouyang2020,ouyang2020sensing,ouyang2023cell}. Examples include endothelial cells forming
capillary-like meshes on soft gels, with a mesh size that tracks
substrate stiffness~\cite{califano2010substrate}; mesenchymal stem cells
forming strings and networks on soft gels~\cite{venugopal2018biomater};
and myoblasts
aligning end to end into strings, with substrate strain patterning their
alignment over many cell lengths~\cite{Khadpekar2019}.

Earlier work established an effective description of this coupling.
Each cell is treated as a contractile force dipole in a linear elastic
medium. The resulting anisotropic interaction aligns neighbors and
favors
strings~\cite{schwarz2002elastic,bischofs2003cell,bischofs2004elastic,schwarz2005physical,bischofs2006collective,schwarz2007soft,Schwarz2013,schwarz2006focal,bischofs2008filamentous,bischofs2009effect,gardel2010cell,guthardt2012contractile}.
Later work extended this picture to finite-size cells with excluded
volume. Dipolar interactions between disk-shaped cells then drive a
transition from isolated cells to chains and percolating networks, which
is optimal at intermediate substrate stiffness~\cite{Noerr2024}. These
interactions also compete with
motility~\cite{bose2022collective,bose2024elastic}, and in fiber networks
their range and strength depend on network
architecture~\cite{kumar2023range}. In all these effective models,
however, cells are points or isotropic disks, and the matrix enters only
through a prescribed pair interaction.

Cell-resolved models include the matrix explicitly. Examples are
discrete-element models~\cite{gardiner2015discrete}, agent-based and
multiscale models~\cite{metzcar2022simple,arellano2025multiscale}, and
cellular Potts models coupled to elastic
substrates~\cite{vanoers2014mechanical,rens2020cell,graner1992potts,kabla2012collective}.
These capture cell deformation and matrix mechanics in detail, but have
been applied mostly to single cells, cell pairs, or sparse populations.
Vertex and phase-field models, by contrast, resolve cell shape in
confluent or very dense layers, but on rigid or implicit
substrates~\cite{Farhadifar2007,staple2010mechanics,Bi2015,Bi2016,palmieri2015multiple,nonomura2012phasefield}.
Particle-based models also reach high densities. They treat cells as
isotropic, often self-propelled, soft
disks~\cite{Szabo2006,Henkes2011,Basan2013,Sepulveda2013}. Some
represent the extracellular environment as a soft gel or as a soft
shoulder around a hard
core~\cite{dutta2019self,das2025biophysical,ghosh2026contact}. These
models capture crowding and jamming, but not cell anisotropy or the matrix
as an explicit connected network.
Moreover, most studies vary mechanical parameters such as matrix
stiffness. The role of geometric parameters, such as cell aspect ratio,
has received little attention.

Real cells are finite, anisotropic bodies. They exclude volume locally
but interact over long range through the matrix. As density increases,
crowding brings cells into contact, which should favor connected
structures. The same crowding, however, restricts the rotations through which elastic interactions align neighbors. How this competition plays out, and how it depends on cell shape, remains unclear. Here we address this with a mesoscopic model. It combines an explicit, discrete elastic matrix with deformable, anisotropic, contractile cells. Rather than mechanical parameters, we vary the geometric ones: the cell
density, measured by the packing fraction $\phi$, and the cell aspect
ratio $\chi$. The explicit matrix
also lets us test directly whether a coarse-grained pair interaction is
transferable across densities.

\begin{figure} [h!]
    \centering
    \includegraphics[width=\columnwidth]{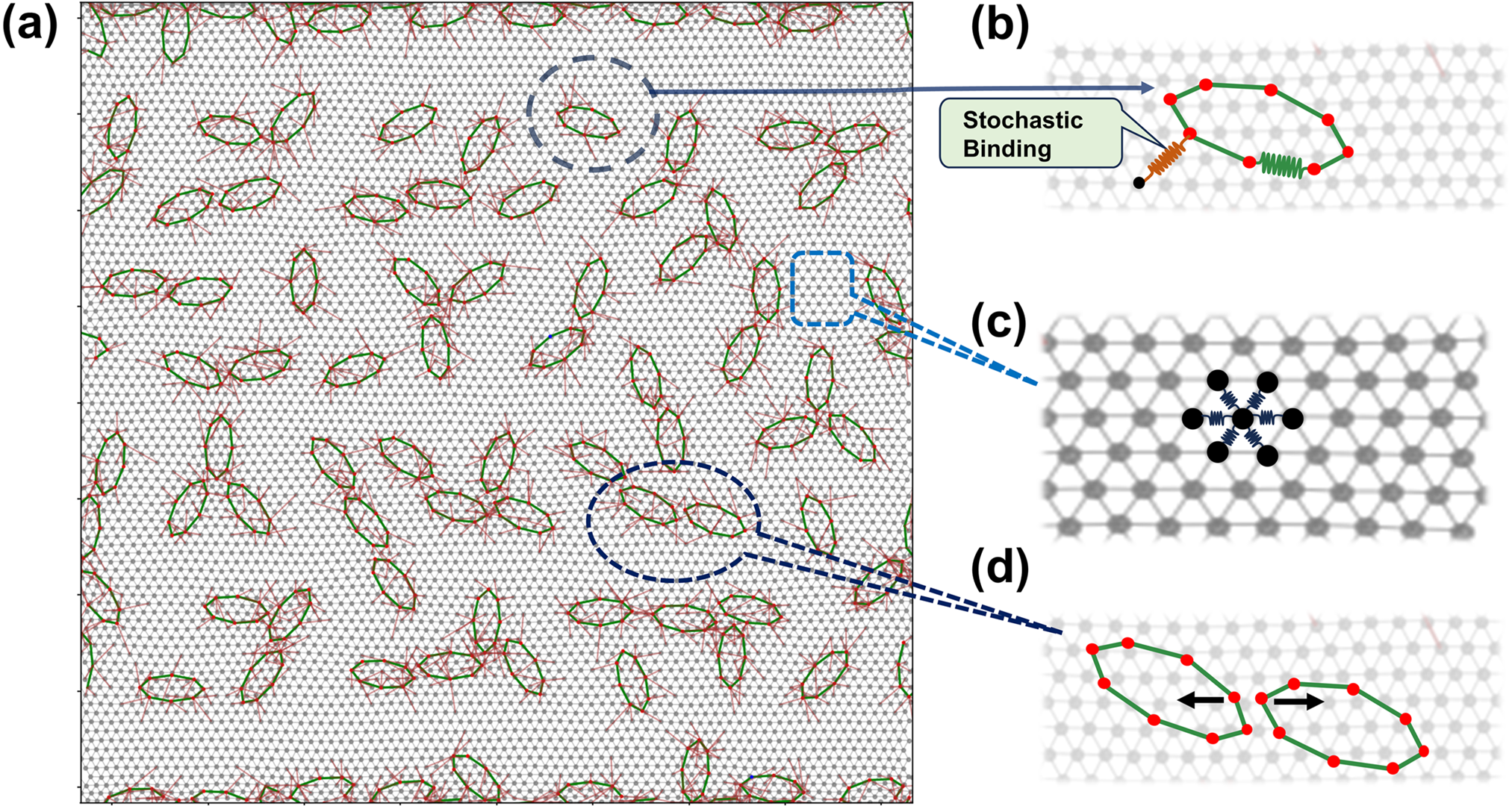}
    \caption{(a) Cell-ECM simulation box. Components of the model: (b) Cell vertices (red) and interconnected springs (green), with the background ECM spring
    (orange), (c) interconnected ECM nodes, and (d) Repulsion between closely spaced cells.}
    \label{fig:Fig1}
\end{figure}

We model a monolayer of deformable, contractile cells in a single
overdamped mechanical framework [Fig.~\ref{fig:Fig1}(a)]. The cells
adhere to and communicate through an elastic extracellular matrix (ECM).
Each cell is a polygon of $N_v=8$ vertices whose shape is set by
\begin{multline}
E_{\mathrm{cell}} = \frac{K_a}{2}(A-A_0)^2 + \frac{K_p}{2}(P-P_0)^2 +\\
\frac{K_b}{2}\sum_i|\mathbf r_{i+1}-2\mathbf r_i+\mathbf r_{i-1}|^2
+ \frac{K_{edge}}{2}\sum_{(i,j)}(s_{ij}-s^{0}_{ij})^2,
\label{eq:Ecell}
\end{multline}
penalizing deviations of the area $A$ and perimeter $P$ from their
preferred values $A_0,P_0$ and resisting bending and edge stretching
(stiffnesses $K_a,K_p,K_b,K_{edge}$)~[Fig.~\ref{fig:Fig1}(b)]. The ECM is a triangular lattice
of nodes linked by harmonic springs ($K_s^{e}$), the minimal isotropic
elastic network in 2D \cite{bischofs2003cell}~[Fig.~\ref{fig:Fig1}(c)]. Cells bind the ECM
through transient harmonic bonds ($K^{c\text{-}e}$) that form
stochastically within a cutoff radius and refresh periodically~[Fig.~\ref{fig:Fig1}(b)],
mimicking focal-adhesion turnover \cite{balaban2001force,
plotnikov2013guiding}. In summary, a contractile cell deforms the matrix, the deformation propagates through the network, and distant cells sense
it through their own bonds, without direct contact.

\begin{figure*}[t]
    \centering
    \includegraphics{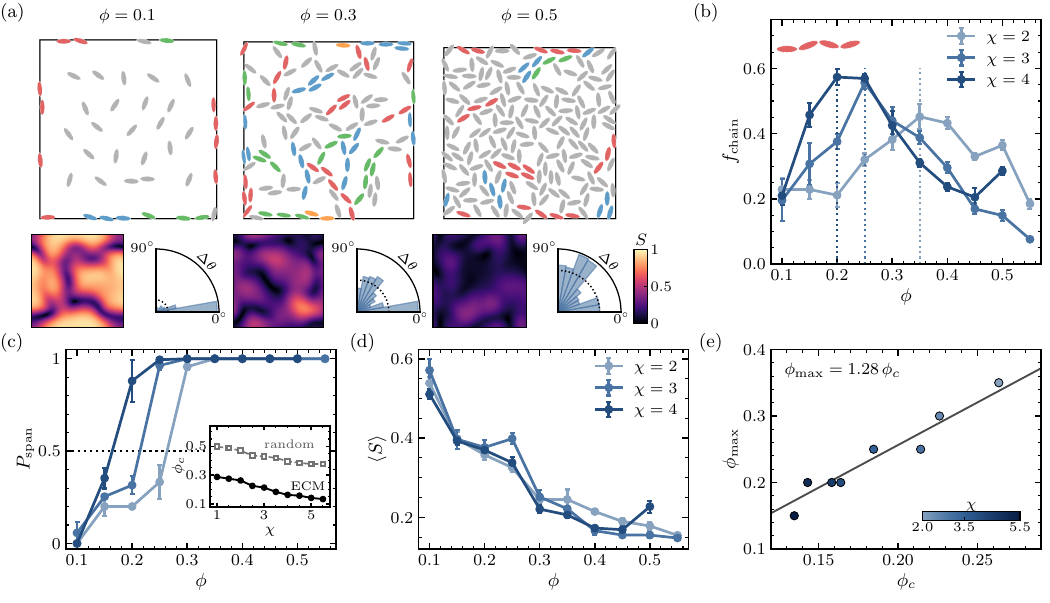}
    \caption{Chain formation is non-monotonic in density ($\phi$: initial
    packing fraction, here and in all figures).
    (a)~Final configurations at $\chi = 3$ for $\phi = 0.1$, $0.3$, and
    $0.5$ (top), with the local nematic order field $S(x,y)$ (bottom left)
    and the distribution $P(\Delta\theta)$ of angles between neighboring
    cells, normalized by its isotropic value (bottom right; dotted arc).
    Cells in the same chain share a color; other cells are gray.
    (b)~Chain-participation fraction $f_{\mathrm{chain}}$ versus $\phi$ for
    $\chi = 2$, $3$, and $4$; dotted lines mark the maxima, $\phi_{\max}$.
    (c)~Fraction of cells in a spanning contact cluster, $P_{\mathrm{span}}$;
    $P_{\mathrm{span}} = 1/2$ defines $\phi_c$. Inset: $\phi_c$ versus $\chi$
    for the matrix model (filled) and random packings of hard cells (open).
    (d)~Mean local nematic order $\langle S\rangle$, the field $S$ of (a) averaged over the box.
    (e)~$\phi_{\max}$ versus $\phi_c$ for $\chi = 2$--$5.5$; the line is the
    linear fit $\phi_{\max} = 1.28\,\phi_c$. Error bars: standard errors
    over independent repeats (details in SM).}
    \label{fig:Fig2}
\end{figure*}

In our model, cells are also \emph{mechanically impenetrable}. A
short-range repulsion $\mathbf F_i^{\mathrm{rep}}$, combining
vertex--vertex and edge--edge steric potentials between different cells
[Fig.~\ref{fig:Fig1}(d)], prevents boundary crossing even for highly
elongated, densely packed cells. It captures genuine cell--cell contact
forces. All vertices and ECM
nodes obey overdamped force balance,
$\gamma\,d\mathbf r_i/dt = \mathbf F_i^{\mathrm{int}} +
\mathbf F_i^{c\text{-}e} + \mathbf F_i^{\mathrm{rep}}$. Lengths are
scaled by $L_0=\sqrt{A_i}$ (initial cell area) and time by
$\tau=\gamma/K_s^{e}$, giving five dimensionless stiffness ratios. We scan two parameters: the cell aspect ratio $\chi\in[1.0,5.5]$ and the
packing fraction $\phi\in[0.10,0.55]$. Details are
given in the Supplemental Material (SM) appended to this Letter.

Here $\phi=NA_i/(L_xL_y)$ is the initial packing fraction of the $N$
cells. Because the preferred area is smaller than the initial one,
cells contract quickly to a steady area slightly above $A_0$,
independent of $\phi$ and $\chi$, while keeping their aspect ratio the same~(Fig.~S1 of the SM). The realized packing fraction is therefore
proportional to $\phi$, and cell shape is set long before the collective
reorganization begins and is not altered by it [Fig.~S1(c)]. The cells
therefore stay under contractile stress, which, transmitted through the
matrix, drives the self-assembly.

Cells in the model interact directly only through steric repulsion;
there is no cell--cell adhesion. Still, randomly seeded cells move toward one another and align end to
end [Fig.~\ref{fig:Fig2}(a)]. Such alignment is predicted for elastic
interactions between force dipoles in a deformable
medium~\cite{bischofs2003cell,schwarz2002elastic} and is observed for myoblasts and mesenchymal stem cells on soft
substrates~\cite{Khadpekar2019,venugopal2018biomater}. At higher density the
contacting cells form a cluster that spans the system [Fig.~S2(a)]. To quantify this organization, we identify chains: clusters of at
least three contacting cells that sit nearly parallel and end to end
(SM). We then measure the fraction $f_{\mathrm{chain}}$ of cells that
belong to a chain. Strikingly, $f_{\mathrm{chain}}$ depends non-monotonically
on density [Fig.~\ref{fig:Fig2}(b)] with a clear maximum at $\phi_{\max}$. Elongated cells (i.e. cells with higher $\chi$) reach this maximum at lower density.

A chain requires two things: cells must come into contact, and
contacting cells must be aligned. Density promotes the first and, as we
now show, hinders the second. Contacts multiply with $\phi$
[Fig.~S2(b)], and above a threshold $\phi_c$ the contact network
percolates [Fig.~\ref{fig:Fig2}(c)]. The threshold decreases as cells
elongate [inset], as expected because elongated objects connect over
larger distances for the same covered
area~\cite{balberg1984excluded,xia1988percolation}. The matrix lowers
it substantially: random sequential packings of hard cells with the
same shape and number density, analyzed with the same criteria,
percolate only at two to three times higher packing fractions [inset;
SM]. Since the cells do not adhere, this shift reflects an effective
attraction transmitted through the matrix, which draws cells into
contact before geometry alone would.

Alignment follows the opposite trend. At low density the local nematic
order $S$ (SM) is high and spatially uniform, whereas at higher
density it breaks into small, weakly ordered patches
[Fig.~\ref{fig:Fig2}(a,d)]. Corrected for a finite-sampling bias, the
matrix enhances alignment only in dilute packings [Fig.~S3(a); SM]. The angles between contacting cells tell the
same story at the level of pairs [Fig.~\ref{fig:Fig2}(a), roses]. At low
density contacting cells are nearly parallel, whereas at high density
their relative orientations are close to isotropic and hardly differ
from those of the same pairs at seeding. Contacts thus multiply with
density, but fewer of them are aligned, and most fail the chain
criterion.

The competition between contact formation and alignment sets the
position of the maximum. For all aspect ratios, $\phi_{\max}$ lies just
above the percolation threshold and is proportional to it
[Fig.~\ref{fig:Fig2}(e)]. Below $\phi_c$ chain formation is limited by
the scarcity of contacts, beyond it by the declining alignment of
contacting cells. The maximum is thus a geometric feature. Perturbing
the matrix stiffness $K_s^{e}$ leaves it essentially unchanged
[Fig.~S4(a)]. Varying the cell--ECM bond stiffness
$K^{c\text{-}e}$ does not rescue dense packings: chains remain rare at
high density for every $K^{c\text{-}e}$ [Fig.~S4(b)]. At low and
intermediate densities, however, $f_{\mathrm{chain}}$ depends
non-monotonically on $K^{c\text{-}e}$. Intermediate stiffness favors
chain formation, whereas stiff bonds anchor cells too strongly to the
matrix for them to self-organize.

\begin{figure}[t!]
    \centering
    \includegraphics{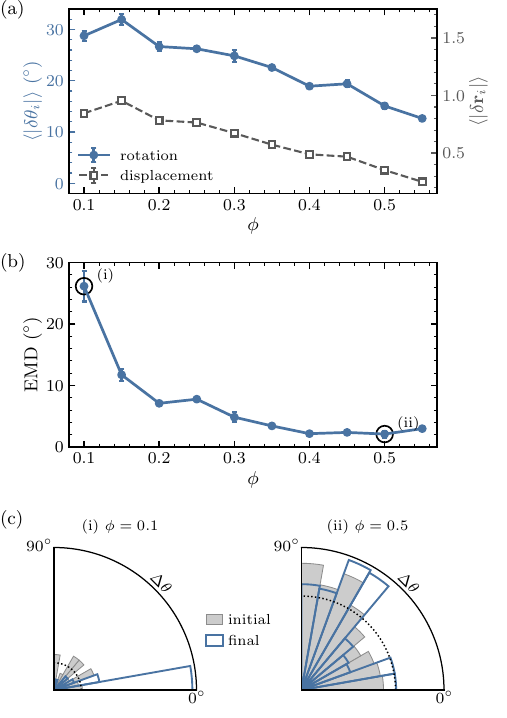}
    \caption{The loss of alignment at high density is kinetic.
    (a)~Mean rotation of the cell axis, $\langle|\delta\theta_i|\rangle$ (circles, left axis), and mean displacement of the cell center, $\langle|\delta\mathbf r_i|\rangle$ (squares, right axis, dimensionless), between the initial and final states, versus $\phi$. (b)~Earth mover's distance between the initial and final distributions of the angle $\Delta\theta$ between the long axes of the cells in contact in the final state, versus $\phi$. Circles mark the examples in (c). (c)~Examples (i) $\phi = 0.1$ and (ii) $\phi = 0.5$: $P(\Delta\theta)$ of the same pairs in the initial (gray bars) and final (outline) states. Dotted arcs represent isotropic values. All results are calculated for aspect ratio $\chi=3$.}
    \label{fig:Fig3}
\end{figure}

A decrease of orientational order with density is unexpected from the
equilibrium physics of anisotropic particles: for hard rods and
ellipses, crowding favors alignment and drives an isotropic--nematic
transition~\cite{onsager1949effects,bates2000phase}.
We therefore ask
whether the poorly aligned configurations at high $\phi$ are truly preferred
by the matrix-mediated interactions or are kinetically trapped. Our observations indicate the latter. First, crowding restricts
motion: both the rotation of the cell axes and the displacement of the
cell centers between the initial and final states decrease steadily
with density [Fig.~\ref{fig:Fig3}(a)]. Second, the angles between
contacting cells are inherited from the initial packing. For the pairs
in contact in the final state, we compare the distribution of
$\Delta\theta$ at the end with that of the same pairs at seeding, using
the earth mover's distance (EMD), the minimal mean angular shift that
maps one distribution onto the other. The EMD falls to nearly zero at
high density [Fig.~\ref{fig:Fig3}(b)]: in dilute packings the matrix
rotates neighbors into parallel alignment [Fig.~\ref{fig:Fig3}(c),
(i)], whereas in dense ones the dynamics leaves the distribution
essentially unchanged, including its slight excess of large angles
[Fig.~\ref{fig:Fig3}(c), (ii)]. %
Third, the outcome depends on the initial orientations. When cells are seeded
parallel, $f_{\mathrm{chain}}$ grows with $\phi$ and saturates instead of
passing through a maximum [Fig.~S3(b,e,f)], and most of the initial order
survives even in dense packings [Fig.~S1(c)]. Crowding therefore does not
destabilize aligned configurations.

The decrease of alignment with density is therefore a kinetic
suppression of ordering, not a property of the preferred configurations:
matrix-mediated torques align cells only while they have room to rotate,
and crowding freezes the orientations set at seeding. Similar
crowding-induced arrest of orientational ordering occurs in colloidal
platelets and ellipsoids~\cite{vanderkooij2000liquid,zheng2011glass} and
in agent-based simulations of elongated cells~\cite{Shi2026}, and is
expected for cells, which lack significant thermal agitation and form
glass-like dense layers~\cite{angelini2011glass,Bi2016}. In confluent
layers of motile, proliferating cells, by contrast, order increases with
density~\cite{kemkemer2000nematic,duclos2014perfect}, an effect attributed
to motility combined with intercellular
friction~\cite{chiang2024intercellular}; the trapping we report should
therefore prevail where migration is slow compared with matrix-mediated
reorientation.

\begin{figure}[t!]
    \centering\includegraphics{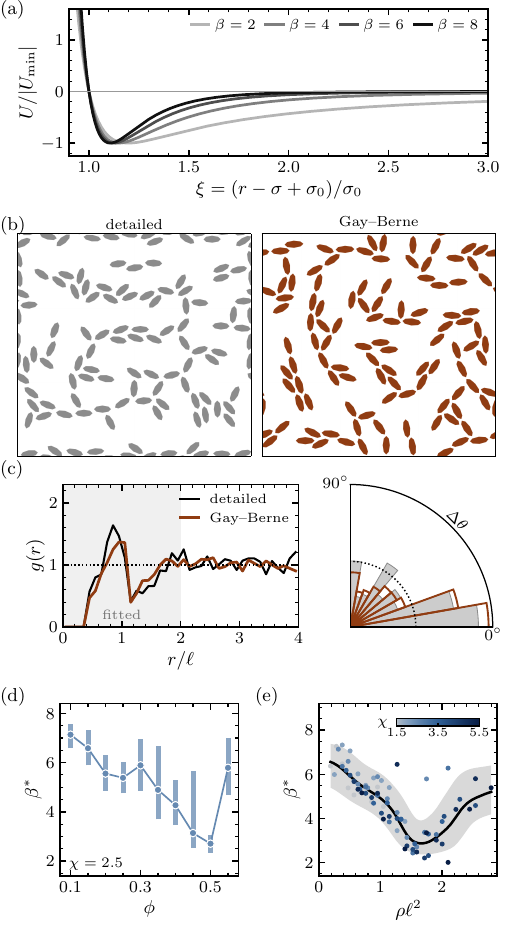}
    \caption{An effective Gay--Berne interaction reproduces the
    self-assembled structures: 
    (a)~Gay--Berne potential, normalized by its well depth, versus $\xi=(r-\sigma+\sigma_0)/\sigma_0$ for $\beta=2$, $4$, $6$, and $8$. 
    (b)~Final configurations at $\phi=0.25$ and $\chi=2.5$: detailed simulation (gray) and Gay--Berne model at the best fit (color).(c)~Pair correlation function $g(r)$, with $r$ in units of the cell
    length $\ell$ (shaded: fitted range $r\le2\ell$), and contact-angle
    distribution $P(\Delta\theta)$ for the case in (b); detailed simulation: black line and gray bars, Gay--Berne model: colored line and outline. (d)~Best-fit exponent $\beta^*$ versus $\phi$ at $\chi=2.5$; bars and dots represent the interquartile range of the relative probability $P(\beta)$ (SM) and its median, respectively. (e)~$\beta^*$ versus the reduced density $\rho\ell^2=4\phi\chi/\pi$ for
    all $(\phi,\chi)$ with $\chi\ge1.5$ (color: $\chi$); line and band: median and interquartile range of the combined $P(\beta)$ (SM).}
    \label{fig:Fig4}
\end{figure}

Because cell shape relaxes long before the cells reorganize, the slow
dynamics is that of rigid anisotropic particles, and we ask whether an
effective pair interaction can reproduce the self-assembled structures.
We use a modified Gay--Berne potential~\cite{gay1981modification,Shi2026},
$U=4\epsilon\,(\xi^{-12}-\xi^{-\beta})$ with
$\xi=(r-\sigma+\sigma_0)/\sigma_0$, in which the contact distance $\sigma$
and the well depth $\epsilon$ depend on the orientations of the two cells
and of their separation [Fig.~\ref{fig:Fig4}(a)]. We take $\sigma_0$ and
the length-to-width ratio from the cell geometry and set the ratio of the
end-to-end to the side-by-side well depth to one, so that neither contact
is favored apriori (SM). The attraction exponent $\beta$, equal to $6$ in the original potential, is the only free parameter. Because the Monte Carlo relaxation below is at zero temperature, only the shape of $U$ matters, not its overall scale; $\beta$ therefore sets the range of the attraction relative to the repulsive core. A smaller $\beta$
gives a longer-ranged attraction [Fig.~\ref{fig:Fig4}(a)]

Starting from the initial configurations of the matrix simulations, we
relax the cells to a local energy minimum by zero-temperature Monte
Carlo simulation. Similar to the detailed model, it has neither thermal
fluctuations nor motility. Next, we choose the $\beta^*$ that best reproduces the pair correlation function $g(r)$ and
the contact-angle distribution $P(\Delta\theta)$ (SM). The best-fit configurations resemble the detailed simulations and both
statistics agree reasonably
[Fig.~\ref{fig:Fig4}(b,c), Fig.~S5(b)].%

The best-fit range depends on density [Fig.~\ref{fig:Fig4}(d)]: a
short-ranged attraction suffices in dilute packings, the range grows with
density, and near jamming steric packing dominates and the range becomes again shorter range. The crossover moves to lower $\phi$ as cells
elongate [Fig.~S5(a)], and all cases collapse when plotted against the
reduced density $\rho\ell^2=4\phi\chi/\pi$, with $\ell$ the cell length,
the natural density variable for anisotropic
particles~\cite{onsager1949effects} [Fig.~\ref{fig:Fig4}(e)]. The range
grows as the contact network approaches percolation and is longest beyond
the chain maximum, where contacting cells have lost their alignment. A single, density-independent pair potential is therefore not
transferable across densities. Experimentally, the range of substrate
deformation and the stiffening between non-touching cells also grow with
seeding density~\cite{venugopal2018biomater}.

We have presented an integrated model of matrix-mediated cell
organization that accounts simultaneously for cell deformability, an
explicit elastic matrix, finite-volume interactions between cells, and
cell anisotropy. Within this framework, packing fraction and cell shape
act together to control the formation of chains. Chain formation is
optimal at an intermediate density, which is dense enough for cells to find
partners, yet dilute enough that they are not kinetically trapped in the
orientations they start from. Because elongated cells connect more
easily, this optimum tracks the percolation threshold of the contact
network and shifts to lower density as cells elongate. A density window for network formation has been reported for
endothelial cells~\cite{Serini2003}, and dense endothelial cultures
form isotropic clusters rather than networks~\cite{Noerr2024}. An
intermediate seeding density also maximizes cooperative,
substrate-strain-guided migration of
myoblasts~\cite{khadpekar2026density}. Our results suggest that
crowding-induced kinetic arrest contributes to the decline of order at
high density.

Coarse-graining the matrix into an effective pair interaction between
rigid anisotropic cells reproduces the structures of the full
simulations statistically. The optimized interaction is long ranged,
consistent with the slowly decaying elastic interactions predicted for
contractile force dipoles~\cite{schwarz2002elastic,bischofs2004elastic}.
Whether the density dependence of its range reflects genuine many-body contributions to the
matrix-mediated forces, which a direct three-cell test could isolate, or
the history dependence of arrested structures remains to be
established.

Several extensions follow naturally: a broader variation of the
mechanical parameters; more deformable and motile cells; mechanical
heterogeneity of the matrix and two-way coupling between cell and matrix
mechanics, including matrix remodeling; denser packings; and a
quantitative comparison with experimentally observed structures to
refine the model. Altogether, the present framework provides a testbed
for disentangling the multiple physical factors that govern how cells
organize through the extracellular matrix.

\begin{acknowledgments}
We thank Abhijit Majumder and Jayant Das for helpful discussions. A.G.\
acknowledges the IPDF fellowship, IIT Bombay. S.D.\ acknowledges the
PMECRGA grant from the Anusandhan National Research Foundation (ANRF),
India, vide file no.\ ANRF/ECRG/2024/001067/ENS.
\end{acknowledgments}

\noindent\textit{Author contributions}---A.G.: model development,
computation, and analysis. R.K.A.: development of the effective model,
its simulations, and analysis. S.D.: conceptualization, analysis,
writing, and funding acquisition.

\medskip
\noindent\textit{Data availability}---The data and code that support the
findings of this article are available from the corresponding authors
upon reasonable request.

\medskip
\noindent\textit{Conflicts of interest}---The authors declare no conflict of
interest.

\medskip
\noindent\textit{AI use disclosure}---Claude (Anthropic; Claude Opus 5.5)
was used to write the simulation software and the analysis and plotting
codes, and to draft and revise the manuscript, strictly under the
direction of the authors. The authors reviewed, independently verified,
and edited all material and take full responsibility for the content of
this manuscript.

\bibliography{references}

\begin{thebibliography}{67}%
\makeatletter
\providecommand \@ifxundefined [1]{%
 \@ifx{#1\undefined}
}%
\providecommand \@ifnum [1]{%
 \ifnum #1\expandafter \@firstoftwo
 \else \expandafter \@secondoftwo
 \fi
}%
\providecommand \@ifx [1]{%
 \ifx #1\expandafter \@firstoftwo
 \else \expandafter \@secondoftwo
 \fi
}%
\providecommand \natexlab [1]{#1}%
\providecommand \enquote  [1]{``#1''}%
\providecommand \bibnamefont  [1]{#1}%
\providecommand \bibfnamefont [1]{#1}%
\providecommand \citenamefont [1]{#1}%
\providecommand \href@noop [0]{\@secondoftwo}%
\providecommand \href [0]{\begingroup \@sanitize@url \@href}%
\providecommand \@href[1]{\@@startlink{#1}\@@href}%
\providecommand \@@href[1]{\endgroup#1\@@endlink}%
\providecommand \@sanitize@url [0]{\catcode `\\12\catcode `\$12\catcode
  `\&12\catcode `\#12\catcode `\^12\catcode `\_12\catcode `\%12\relax}%
\providecommand \@@startlink[1]{}%
\providecommand \@@endlink[0]{}%
\providecommand \url  [0]{\begingroup\@sanitize@url \@url }%
\providecommand \@url [1]{\endgroup\@href {#1}{\urlprefix }}%
\providecommand \urlprefix  [0]{URL }%
\providecommand \Eprint [0]{\href }%
\providecommand \doibase [0]{https://doi.org/}%
\providecommand \selectlanguage [0]{\@gobble}%
\providecommand \bibinfo  [0]{\@secondoftwo}%
\providecommand \bibfield  [0]{\@secondoftwo}%
\providecommand \translation [1]{[#1]}%
\providecommand \BibitemOpen [0]{}%
\providecommand \bibitemStop [0]{}%
\providecommand \bibitemNoStop [0]{.\EOS\space}%
\providecommand \EOS [0]{\spacefactor3000\relax}%
\providecommand \BibitemShut  [1]{\csname bibitem#1\endcsname}%
\let\auto@bib@innerbib\@empty
\bibitem [{\citenamefont {Discher}\ \emph {et~al.}(2005)\citenamefont
  {Discher}, \citenamefont {Janmey},\ and\ \citenamefont
  {Wang}}]{discher2005tissue}%
  \BibitemOpen
  \bibfield  {author} {\bibinfo {author} {\bibfnamefont {D.~E.}\ \bibnamefont
  {Discher}}, \bibinfo {author} {\bibfnamefont {P.}~\bibnamefont {Janmey}},\
  and\ \bibinfo {author} {\bibfnamefont {Y.-L.}\ \bibnamefont {Wang}},\
  }\bibfield  {title} {\bibinfo {title} {Tissue cells feel and respond to the
  stiffness of their substrate},\ }\href
  {https://doi.org/10.1126/science.1116995} {\bibfield  {journal} {\bibinfo
  {journal} {Science}\ }\textbf {\bibinfo {volume} {310}},\ \bibinfo {pages}
  {1139} (\bibinfo {year} {2005})}\BibitemShut {NoStop}%
\bibitem [{\citenamefont {Humphrey}\ \emph {et~al.}(2014)\citenamefont
  {Humphrey}, \citenamefont {Dufresne},\ and\ \citenamefont
  {Schwartz}}]{Humphrey2014}%
  \BibitemOpen
  \bibfield  {author} {\bibinfo {author} {\bibfnamefont {J.~D.}\ \bibnamefont
  {Humphrey}}, \bibinfo {author} {\bibfnamefont {E.~R.}\ \bibnamefont
  {Dufresne}},\ and\ \bibinfo {author} {\bibfnamefont {M.~A.}\ \bibnamefont
  {Schwartz}},\ }\bibfield  {title} {\bibinfo {title} {Mechanotransduction and
  extracellular matrix homeostasis},\ }\href {https://doi.org/10.1038/nrm3896}
  {\bibfield  {journal} {\bibinfo  {journal} {Nature Reviews Molecular Cell
  Biology}\ }\textbf {\bibinfo {volume} {15}},\ \bibinfo {pages} {802}
  (\bibinfo {year} {2014})}\BibitemShut {NoStop}%
\bibitem [{\citenamefont {Friedl}\ and\ \citenamefont
  {Gilmour}(2009)}]{friedl2009collective}%
  \BibitemOpen
  \bibfield  {author} {\bibinfo {author} {\bibfnamefont {P.}~\bibnamefont
  {Friedl}}\ and\ \bibinfo {author} {\bibfnamefont {D.}~\bibnamefont
  {Gilmour}},\ }\bibfield  {title} {\bibinfo {title} {Collective cell migration
  in morphogenesis, regeneration and cancer},\ }\href
  {https://doi.org/10.1038/nrm2720} {\bibfield  {journal} {\bibinfo  {journal}
  {Nature Reviews Molecular Cell Biology}\ }\textbf {\bibinfo {volume} {10}},\
  \bibinfo {pages} {445} (\bibinfo {year} {2009})}\BibitemShut {NoStop}%
\bibitem [{\citenamefont {Wirtz}\ \emph {et~al.}(2011)\citenamefont {Wirtz},
  \citenamefont {Konstantopoulos},\ and\ \citenamefont
  {Searson}}]{wirtz2011physical}%
  \BibitemOpen
  \bibfield  {author} {\bibinfo {author} {\bibfnamefont {D.}~\bibnamefont
  {Wirtz}}, \bibinfo {author} {\bibfnamefont {K.}~\bibnamefont
  {Konstantopoulos}},\ and\ \bibinfo {author} {\bibfnamefont {P.~C.}\
  \bibnamefont {Searson}},\ }\bibfield  {title} {\bibinfo {title} {The physics
  of cancer: The role of physical interactions and mechanical forces in
  metastasis},\ }\href {https://doi.org/10.1038/nrc3080} {\bibfield  {journal}
  {\bibinfo  {journal} {Nature Reviews Cancer}\ }\textbf {\bibinfo {volume}
  {11}},\ \bibinfo {pages} {512} (\bibinfo {year} {2011})}\BibitemShut
  {NoStop}%
\bibitem [{\citenamefont {Rubenstein}\ and\ \citenamefont
  {Kaufman}(2008)}]{rubenstein2008role}%
  \BibitemOpen
  \bibfield  {author} {\bibinfo {author} {\bibfnamefont {B.~M.}\ \bibnamefont
  {Rubenstein}}\ and\ \bibinfo {author} {\bibfnamefont {L.~J.}\ \bibnamefont
  {Kaufman}},\ }\bibfield  {title} {\bibinfo {title} {The role of extracellular
  matrix in glioma invasion: A cellular potts model approach},\ }\href
  {https://doi.org/10.1529/biophysj.108.140624} {\bibfield  {journal} {\bibinfo
   {journal} {Biophys. J.}\ }\textbf {\bibinfo {volume} {95}},\ \bibinfo
  {pages} {5661} (\bibinfo {year} {2008})}\BibitemShut {NoStop}%
\bibitem [{\citenamefont {Balaban}\ \emph {et~al.}(2001)\citenamefont
  {Balaban}, \citenamefont {Schwarz}, \citenamefont {Riveline}, \citenamefont
  {Goichberg}, \citenamefont {Tzur}, \citenamefont {Sabanay}, \citenamefont
  {Mahalu}, \citenamefont {Safran}, \citenamefont {Bershadsky}, \citenamefont
  {Addadi},\ and\ \citenamefont {Geiger}}]{balaban2001force}%
  \BibitemOpen
  \bibfield  {author} {\bibinfo {author} {\bibfnamefont {N.~Q.}\ \bibnamefont
  {Balaban}}, \bibinfo {author} {\bibfnamefont {U.~S.}\ \bibnamefont
  {Schwarz}}, \bibinfo {author} {\bibfnamefont {D.}~\bibnamefont {Riveline}},
  \bibinfo {author} {\bibfnamefont {P.}~\bibnamefont {Goichberg}}, \bibinfo
  {author} {\bibfnamefont {G.}~\bibnamefont {Tzur}}, \bibinfo {author}
  {\bibfnamefont {I.}~\bibnamefont {Sabanay}}, \bibinfo {author} {\bibfnamefont
  {D.}~\bibnamefont {Mahalu}}, \bibinfo {author} {\bibfnamefont
  {S.}~\bibnamefont {Safran}}, \bibinfo {author} {\bibfnamefont
  {A.}~\bibnamefont {Bershadsky}}, \bibinfo {author} {\bibfnamefont
  {L.}~\bibnamefont {Addadi}},\ and\ \bibinfo {author} {\bibfnamefont
  {B.}~\bibnamefont {Geiger}},\ }\bibfield  {title} {\bibinfo {title} {Force
  and focal adhesion assembly: A close relationship studied using elastic
  micropatterned substrates},\ }\href {https://doi.org/10.1038/35074532}
  {\bibfield  {journal} {\bibinfo  {journal} {Nature Cell Biology}\ }\textbf
  {\bibinfo {volume} {3}},\ \bibinfo {pages} {466} (\bibinfo {year}
  {2001})}\BibitemShut {NoStop}%
\bibitem [{\citenamefont {Plotnikov}\ and\ \citenamefont
  {Waterman}(2013)}]{plotnikov2013guiding}%
  \BibitemOpen
  \bibfield  {author} {\bibinfo {author} {\bibfnamefont {S.~V.}\ \bibnamefont
  {Plotnikov}}\ and\ \bibinfo {author} {\bibfnamefont {C.~M.}\ \bibnamefont
  {Waterman}},\ }\bibfield  {title} {\bibinfo {title} {Guiding cell migration
  by tugging},\ }\href {https://doi.org/10.1016/j.ceb.2013.06.003} {\bibfield
  {journal} {\bibinfo  {journal} {Current Opinion in Cell Biology}\ }\textbf
  {\bibinfo {volume} {25}},\ \bibinfo {pages} {619} (\bibinfo {year}
  {2013})}\BibitemShut {NoStop}%
\bibitem [{\citenamefont {Reinhart-King}\ \emph {et~al.}(2008)\citenamefont
  {Reinhart-King}, \citenamefont {Dembo},\ and\ \citenamefont
  {Hammer}}]{Reinhart2008}%
  \BibitemOpen
  \bibfield  {author} {\bibinfo {author} {\bibfnamefont {C.~A.}\ \bibnamefont
  {Reinhart-King}}, \bibinfo {author} {\bibfnamefont {M.}~\bibnamefont
  {Dembo}},\ and\ \bibinfo {author} {\bibfnamefont {D.~A.}\ \bibnamefont
  {Hammer}},\ }\bibfield  {title} {\bibinfo {title} {Cell--cell mechanical
  communication through compliant substrates},\ }\href
  {https://doi.org/10.1529/biophysj.107.127662} {\bibfield  {journal} {\bibinfo
   {journal} {Biophysical Journal}\ }\textbf {\bibinfo {volume} {95}},\
  \bibinfo {pages} {6044} (\bibinfo {year} {2008})}\BibitemShut {NoStop}%
\bibitem [{\citenamefont {Wang}\ \emph {et~al.}(2001)\citenamefont {Wang},
  \citenamefont {Dembo}, \citenamefont {Hanks},\ and\ \citenamefont
  {Wang}}]{Wang2001}%
  \BibitemOpen
  \bibfield  {author} {\bibinfo {author} {\bibfnamefont {H.-B.}\ \bibnamefont
  {Wang}}, \bibinfo {author} {\bibfnamefont {M.}~\bibnamefont {Dembo}},
  \bibinfo {author} {\bibfnamefont {S.~K.}\ \bibnamefont {Hanks}},\ and\
  \bibinfo {author} {\bibfnamefont {Y.-L.}\ \bibnamefont {Wang}},\ }\bibfield
  {title} {\bibinfo {title} {Focal adhesion kinase is involved in
  mechanosensing during fibroblast migration},\ }\href
  {https://doi.org/10.1073/pnas.201201198} {\bibfield  {journal} {\bibinfo
  {journal} {Proceedings of the National Academy of Sciences}\ }\textbf
  {\bibinfo {volume} {98}},\ \bibinfo {pages} {11295} (\bibinfo {year}
  {2001})}\BibitemShut {NoStop}%
\bibitem [{\citenamefont {Bischofs}\ and\ \citenamefont
  {Schwarz}(2003)}]{bischofs2003cell}%
  \BibitemOpen
  \bibfield  {author} {\bibinfo {author} {\bibfnamefont {I.~B.}\ \bibnamefont
  {Bischofs}}\ and\ \bibinfo {author} {\bibfnamefont {U.~S.}\ \bibnamefont
  {Schwarz}},\ }\bibfield  {title} {\bibinfo {title} {Cell organization in soft
  media due to active mechanosensing},\ }\href
  {https://doi.org/10.1073/pnas.1233544100} {\bibfield  {journal} {\bibinfo
  {journal} {Proceedings of the National Academy of Sciences}\ }\textbf
  {\bibinfo {volume} {100}},\ \bibinfo {pages} {9274} (\bibinfo {year}
  {2003})}\BibitemShut {NoStop}%
\bibitem [{\citenamefont {Lo}\ \emph {et~al.}(2000)\citenamefont {Lo},
  \citenamefont {Wang}, \citenamefont {Dembo},\ and\ \citenamefont
  {Wang}}]{lo2000cell}%
  \BibitemOpen
  \bibfield  {author} {\bibinfo {author} {\bibfnamefont {C.-M.}\ \bibnamefont
  {Lo}}, \bibinfo {author} {\bibfnamefont {H.-B.}\ \bibnamefont {Wang}},
  \bibinfo {author} {\bibfnamefont {M.}~\bibnamefont {Dembo}},\ and\ \bibinfo
  {author} {\bibfnamefont {Y.-L.}\ \bibnamefont {Wang}},\ }\bibfield  {title}
  {\bibinfo {title} {Cell movement is guided by the rigidity of the
  substrate},\ }\href {https://doi.org/10.1016/S0006-3495(00)76279-5}
  {\bibfield  {journal} {\bibinfo  {journal} {Biophysical Journal}\ }\textbf
  {\bibinfo {volume} {79}},\ \bibinfo {pages} {144} (\bibinfo {year}
  {2000})}\BibitemShut {NoStop}%
\bibitem [{\citenamefont {Wang}\ \emph {et~al.}(2014)\citenamefont {Wang},
  \citenamefont {Abhilash}, \citenamefont {Chen}, \citenamefont {Wells},\ and\
  \citenamefont {Shenoy}}]{wang2014long}%
  \BibitemOpen
  \bibfield  {author} {\bibinfo {author} {\bibfnamefont {H.}~\bibnamefont
  {Wang}}, \bibinfo {author} {\bibfnamefont {A.}~\bibnamefont {Abhilash}},
  \bibinfo {author} {\bibfnamefont {C.~S.}\ \bibnamefont {Chen}}, \bibinfo
  {author} {\bibfnamefont {R.~G.}\ \bibnamefont {Wells}},\ and\ \bibinfo
  {author} {\bibfnamefont {V.~B.}\ \bibnamefont {Shenoy}},\ }\bibfield  {title}
  {\bibinfo {title} {Long-range force transmission in fibrous matrices enabled
  by tension-driven alignment of fibers},\ }\href
  {https://doi.org/10.1016/j.bpj.2014.09.044} {\bibfield  {journal} {\bibinfo
  {journal} {Biophysical Journal}\ }\textbf {\bibinfo {volume} {107}},\
  \bibinfo {pages} {2592} (\bibinfo {year} {2014})}\BibitemShut {NoStop}%
\bibitem [{\citenamefont {Ouyang}\ \emph
  {et~al.}(2020{\natexlab{a}})\citenamefont {Ouyang}, \citenamefont {Qian},
  \citenamefont {Bu}, \citenamefont {Jin}, \citenamefont {Wang}, \citenamefont
  {Zhu}, \citenamefont {Liu}, \citenamefont {Pan},\ and\ \citenamefont
  {Deng}}]{Ouyang2020}%
  \BibitemOpen
  \bibfield  {author} {\bibinfo {author} {\bibfnamefont {M.}~\bibnamefont
  {Ouyang}}, \bibinfo {author} {\bibfnamefont {Z.}~\bibnamefont {Qian}},
  \bibinfo {author} {\bibfnamefont {B.}~\bibnamefont {Bu}}, \bibinfo {author}
  {\bibfnamefont {Y.}~\bibnamefont {Jin}}, \bibinfo {author} {\bibfnamefont
  {J.}~\bibnamefont {Wang}}, \bibinfo {author} {\bibfnamefont {Y.}~\bibnamefont
  {Zhu}}, \bibinfo {author} {\bibfnamefont {L.}~\bibnamefont {Liu}}, \bibinfo
  {author} {\bibfnamefont {Y.}~\bibnamefont {Pan}},\ and\ \bibinfo {author}
  {\bibfnamefont {L.}~\bibnamefont {Deng}},\ }\bibfield  {title} {\bibinfo
  {title} {Network morphology of airway smooth muscle cells cultured on
  three-dimensional matrigel},\ }\href
  {https://doi.org/10.1021/acsbiomaterials.0c00946} {\bibfield  {journal}
  {\bibinfo  {journal} {ACS Biomaterials Science \& Engineering}\ }\textbf
  {\bibinfo {volume} {6}},\ \bibinfo {pages} {5833} (\bibinfo {year}
  {2020}{\natexlab{a}})}\BibitemShut {NoStop}%
\bibitem [{\citenamefont {Ouyang}\ \emph
  {et~al.}(2020{\natexlab{b}})\citenamefont {Ouyang}, \citenamefont {Qian},
  \citenamefont {Bu}, \citenamefont {Jin}, \citenamefont {Wang}, \citenamefont
  {Zhu}, \citenamefont {Liu}, \citenamefont {Pan},\ and\ \citenamefont
  {Deng}}]{ouyang2020sensing}%
  \BibitemOpen
  \bibfield  {author} {\bibinfo {author} {\bibfnamefont {M.}~\bibnamefont
  {Ouyang}}, \bibinfo {author} {\bibfnamefont {Z.}~\bibnamefont {Qian}},
  \bibinfo {author} {\bibfnamefont {B.}~\bibnamefont {Bu}}, \bibinfo {author}
  {\bibfnamefont {Y.}~\bibnamefont {Jin}}, \bibinfo {author} {\bibfnamefont
  {J.}~\bibnamefont {Wang}}, \bibinfo {author} {\bibfnamefont {Y.}~\bibnamefont
  {Zhu}}, \bibinfo {author} {\bibfnamefont {L.}~\bibnamefont {Liu}}, \bibinfo
  {author} {\bibfnamefont {Y.}~\bibnamefont {Pan}},\ and\ \bibinfo {author}
  {\bibfnamefont {L.}~\bibnamefont {Deng}},\ }\bibfield  {title} {\bibinfo
  {title} {Sensing traction force on the matrix induces cell--cell distant
  mechanical communications for self-assembly},\ }\href@noop {} {\bibfield
  {journal} {\bibinfo  {journal} {ACS biomaterials science \& engineering}\
  }\textbf {\bibinfo {volume} {6}},\ \bibinfo {pages} {5833} (\bibinfo {year}
  {2020}{\natexlab{b}})}\BibitemShut {NoStop}%
\bibitem [{\citenamefont {Ouyang}\ \emph {et~al.}(2023)\citenamefont {Ouyang},
  \citenamefont {Hu}, \citenamefont {Chen}, \citenamefont {Li}, \citenamefont
  {Ji}, \citenamefont {Qiu}, \citenamefont {Zhu}, \citenamefont {Ji},
  \citenamefont {Bu},\ and\ \citenamefont {Deng}}]{ouyang2023cell}%
  \BibitemOpen
  \bibfield  {author} {\bibinfo {author} {\bibfnamefont {M.}~\bibnamefont
  {Ouyang}}, \bibinfo {author} {\bibfnamefont {Y.}~\bibnamefont {Hu}}, \bibinfo
  {author} {\bibfnamefont {W.}~\bibnamefont {Chen}}, \bibinfo {author}
  {\bibfnamefont {H.}~\bibnamefont {Li}}, \bibinfo {author} {\bibfnamefont
  {Y.}~\bibnamefont {Ji}}, \bibinfo {author} {\bibfnamefont {L.}~\bibnamefont
  {Qiu}}, \bibinfo {author} {\bibfnamefont {L.}~\bibnamefont {Zhu}}, \bibinfo
  {author} {\bibfnamefont {B.}~\bibnamefont {Ji}}, \bibinfo {author}
  {\bibfnamefont {B.}~\bibnamefont {Bu}},\ and\ \bibinfo {author}
  {\bibfnamefont {L.}~\bibnamefont {Deng}},\ }\bibfield  {title} {\bibinfo
  {title} {Cell mechanics regulates the dynamic anisotropic remodeling of
  fibril matrix at large scale},\ }\href
  {https://doi.org/10.34133/research.0270} {\bibfield  {journal} {\bibinfo
  {journal} {Research}\ }\textbf {\bibinfo {volume} {6}},\ \bibinfo {pages}
  {0270} (\bibinfo {year} {2023})}\BibitemShut {NoStop}%
\bibitem [{\citenamefont {Califano}\ and\ \citenamefont
  {Reinhart-King}(2010)}]{califano2010substrate}%
  \BibitemOpen
  \bibfield  {author} {\bibinfo {author} {\bibfnamefont {J.~P.}\ \bibnamefont
  {Califano}}\ and\ \bibinfo {author} {\bibfnamefont {C.~A.}\ \bibnamefont
  {Reinhart-King}},\ }\bibfield  {title} {\bibinfo {title} {Substrate stiffness
  and cell area predict cellular traction stresses in single cells and cells in
  contact},\ }\href {https://doi.org/10.1007/s12195-010-0102-6} {\bibfield
  {journal} {\bibinfo  {journal} {Cellular and Molecular Bioengineering}\
  }\textbf {\bibinfo {volume} {3}},\ \bibinfo {pages} {68} (\bibinfo {year}
  {2010})}\BibitemShut {NoStop}%
\bibitem [{\citenamefont {Venugopal}\ \emph {et~al.}(2018)\citenamefont
  {Venugopal}, \citenamefont {Mogha}, \citenamefont {Dhawan},\ and\
  \citenamefont {Majumder}}]{venugopal2018biomater}%
  \BibitemOpen
  \bibfield  {author} {\bibinfo {author} {\bibfnamefont {B.}~\bibnamefont
  {Venugopal}}, \bibinfo {author} {\bibfnamefont {P.}~\bibnamefont {Mogha}},
  \bibinfo {author} {\bibfnamefont {J.}~\bibnamefont {Dhawan}},\ and\ \bibinfo
  {author} {\bibfnamefont {A.}~\bibnamefont {Majumder}},\ }\bibfield  {title}
  {\bibinfo {title} {Cell density overrides the effect of substrate stiffness
  on human mesenchymal stem cells morphology and proliferation},\ }\href
  {https://doi.org/10.1039/C7BM00853H} {\bibfield  {journal} {\bibinfo
  {journal} {Biomaterials Science}\ }\textbf {\bibinfo {volume} {6}},\ \bibinfo
  {pages} {1109} (\bibinfo {year} {2018})}\BibitemShut {NoStop}%
\bibitem [{\citenamefont {Khadpekar}\ \emph {et~al.}(2025)\citenamefont
  {Khadpekar}, \citenamefont {Mistry}, \citenamefont {Dwivedi}, \citenamefont
  {Paspunurwar}, \citenamefont {Tandaiya},\ and\ \citenamefont
  {Majumder}}]{Khadpekar2019}%
  \BibitemOpen
  \bibfield  {author} {\bibinfo {author} {\bibfnamefont {A.}~\bibnamefont
  {Khadpekar}}, \bibinfo {author} {\bibfnamefont {K.}~\bibnamefont {Mistry}},
  \bibinfo {author} {\bibfnamefont {N.}~\bibnamefont {Dwivedi}}, \bibinfo
  {author} {\bibfnamefont {A.}~\bibnamefont {Paspunurwar}}, \bibinfo {author}
  {\bibfnamefont {P.}~\bibnamefont {Tandaiya}},\ and\ \bibinfo {author}
  {\bibfnamefont {A.}~\bibnamefont {Majumder}},\ }\bibfield  {title} {\bibinfo
  {title} {Inhomogeneous substrate strain-driven long-range cellular
  patterning},\ }\href {https://doi.org/10.1016/j.xcrp.2025.102456} {\bibfield
  {journal} {\bibinfo  {journal} {Cell Rep. Phys. Sci.}\ }\textbf {\bibinfo
  {volume} {6}},\ \bibinfo {pages} {102456} (\bibinfo {year}
  {2025})}\BibitemShut {NoStop}%
\bibitem [{\citenamefont {Schwarz}\ and\ \citenamefont
  {Safran}(2002)}]{schwarz2002elastic}%
  \BibitemOpen
  \bibfield  {author} {\bibinfo {author} {\bibfnamefont {U.~S.}\ \bibnamefont
  {Schwarz}}\ and\ \bibinfo {author} {\bibfnamefont {S.~A.}\ \bibnamefont
  {Safran}},\ }\bibfield  {title} {\bibinfo {title} {Elastic interactions of
  cells},\ }\href {https://doi.org/10.1103/PhysRevLett.88.048102} {\bibfield
  {journal} {\bibinfo  {journal} {Physical Review Letters}\ }\textbf {\bibinfo
  {volume} {88}},\ \bibinfo {pages} {048102} (\bibinfo {year}
  {2002})}\BibitemShut {NoStop}%
\bibitem [{\citenamefont {Bischofs}\ \emph {et~al.}(2004)\citenamefont
  {Bischofs}, \citenamefont {Safran},\ and\ \citenamefont
  {Schwarz}}]{bischofs2004elastic}%
  \BibitemOpen
  \bibfield  {author} {\bibinfo {author} {\bibfnamefont {I.~B.}\ \bibnamefont
  {Bischofs}}, \bibinfo {author} {\bibfnamefont {S.~A.}\ \bibnamefont
  {Safran}},\ and\ \bibinfo {author} {\bibfnamefont {U.~S.}\ \bibnamefont
  {Schwarz}},\ }\bibfield  {title} {\bibinfo {title} {Elastic interactions of
  active cells with soft materials},\ }\href
  {https://doi.org/10.1103/PhysRevE.69.021911} {\bibfield  {journal} {\bibinfo
  {journal} {Phys. Rev. E}\ }\textbf {\bibinfo {volume} {69}},\ \bibinfo
  {pages} {021911} (\bibinfo {year} {2004})}\BibitemShut {NoStop}%
\bibitem [{\citenamefont {Schwarz}\ and\ \citenamefont
  {Bischofs}(2005)}]{schwarz2005physical}%
  \BibitemOpen
  \bibfield  {author} {\bibinfo {author} {\bibfnamefont {U.~S.}\ \bibnamefont
  {Schwarz}}\ and\ \bibinfo {author} {\bibfnamefont {I.~B.}\ \bibnamefont
  {Bischofs}},\ }\bibfield  {title} {\bibinfo {title} {Physical determinants of
  cell organization in soft media},\ }\href
  {https://doi.org/10.1016/j.medengphy.2005.04.007} {\bibfield  {journal}
  {\bibinfo  {journal} {Med. Eng. Phys.}\ }\textbf {\bibinfo {volume} {27}},\
  \bibinfo {pages} {763} (\bibinfo {year} {2005})}\BibitemShut {NoStop}%
\bibitem [{\citenamefont {Bischofs}\ and\ \citenamefont
  {Schwarz}(2006)}]{bischofs2006collective}%
  \BibitemOpen
  \bibfield  {author} {\bibinfo {author} {\bibfnamefont {I.~B.}\ \bibnamefont
  {Bischofs}}\ and\ \bibinfo {author} {\bibfnamefont {U.~S.}\ \bibnamefont
  {Schwarz}},\ }\bibfield  {title} {\bibinfo {title} {Collective effects in
  cellular structure formation mediated by compliant environments: A {Monte
  Carlo} study},\ }\href {https://doi.org/10.1016/j.actbio.2006.01.002}
  {\bibfield  {journal} {\bibinfo  {journal} {Acta Biomater.}\ }\textbf
  {\bibinfo {volume} {2}},\ \bibinfo {pages} {253} (\bibinfo {year}
  {2006})}\BibitemShut {NoStop}%
\bibitem [{\citenamefont {Schwarz}(2007)}]{schwarz2007soft}%
  \BibitemOpen
  \bibfield  {author} {\bibinfo {author} {\bibfnamefont {U.~S.}\ \bibnamefont
  {Schwarz}},\ }\bibfield  {title} {\bibinfo {title} {Soft matters in cell
  adhesion: rigidity sensing on soft elastic substrates},\ }\href
  {https://doi.org/10.1039/B606409D} {\bibfield  {journal} {\bibinfo  {journal}
  {Soft Matter}\ }\textbf {\bibinfo {volume} {3}},\ \bibinfo {pages} {263}
  (\bibinfo {year} {2007})}\BibitemShut {NoStop}%
\bibitem [{\citenamefont {Schwarz}\ and\ \citenamefont
  {Safran}(2013)}]{Schwarz2013}%
  \BibitemOpen
  \bibfield  {author} {\bibinfo {author} {\bibfnamefont {U.~S.}\ \bibnamefont
  {Schwarz}}\ and\ \bibinfo {author} {\bibfnamefont {S.~A.}\ \bibnamefont
  {Safran}},\ }\bibfield  {title} {\bibinfo {title} {Physics of adherent
  cells},\ }\href {https://doi.org/10.1103/RevModPhys.85.1327} {\bibfield
  {journal} {\bibinfo  {journal} {Reviews of Modern Physics}\ }\textbf
  {\bibinfo {volume} {85}},\ \bibinfo {pages} {1327} (\bibinfo {year}
  {2013})}\BibitemShut {NoStop}%
\bibitem [{\citenamefont {Schwarz}\ \emph {et~al.}(2006)\citenamefont
  {Schwarz}, \citenamefont {Erdmann},\ and\ \citenamefont
  {Bischofs}}]{schwarz2006focal}%
  \BibitemOpen
  \bibfield  {author} {\bibinfo {author} {\bibfnamefont {U.~S.}\ \bibnamefont
  {Schwarz}}, \bibinfo {author} {\bibfnamefont {T.}~\bibnamefont {Erdmann}},\
  and\ \bibinfo {author} {\bibfnamefont {I.~B.}\ \bibnamefont {Bischofs}},\
  }\bibfield  {title} {\bibinfo {title} {Focal adhesions as mechanosensors: the
  two-spring model},\ }\href@noop {} {\bibfield  {journal} {\bibinfo  {journal}
  {Biosystems}\ }\textbf {\bibinfo {volume} {83}},\ \bibinfo {pages} {225}
  (\bibinfo {year} {2006})}\BibitemShut {NoStop}%
\bibitem [{\citenamefont {Bischofs}\ \emph {et~al.}(2008)\citenamefont
  {Bischofs}, \citenamefont {Klein}, \citenamefont {Lehnert}, \citenamefont
  {Bastmeyer},\ and\ \citenamefont {Schwarz}}]{bischofs2008filamentous}%
  \BibitemOpen
  \bibfield  {author} {\bibinfo {author} {\bibfnamefont {I.~B.}\ \bibnamefont
  {Bischofs}}, \bibinfo {author} {\bibfnamefont {F.}~\bibnamefont {Klein}},
  \bibinfo {author} {\bibfnamefont {D.}~\bibnamefont {Lehnert}}, \bibinfo
  {author} {\bibfnamefont {M.}~\bibnamefont {Bastmeyer}},\ and\ \bibinfo
  {author} {\bibfnamefont {U.~S.}\ \bibnamefont {Schwarz}},\ }\bibfield
  {title} {\bibinfo {title} {Filamentous network mechanics and active
  contractility determine cell and tissue shape},\ }\href
  {https://doi.org/10.1529/biophysj.108.134296} {\bibfield  {journal} {\bibinfo
   {journal} {Biophys. J.}\ }\textbf {\bibinfo {volume} {95}},\ \bibinfo
  {pages} {3488} (\bibinfo {year} {2008})}\BibitemShut {NoStop}%
\bibitem [{\citenamefont {Bischofs}\ \emph {et~al.}(2009)\citenamefont
  {Bischofs}, \citenamefont {Schmidt},\ and\ \citenamefont
  {Schwarz}}]{bischofs2009effect}%
  \BibitemOpen
  \bibfield  {author} {\bibinfo {author} {\bibfnamefont {I.~B.}\ \bibnamefont
  {Bischofs}}, \bibinfo {author} {\bibfnamefont {S.~S.}\ \bibnamefont
  {Schmidt}},\ and\ \bibinfo {author} {\bibfnamefont {U.~S.}\ \bibnamefont
  {Schwarz}},\ }\bibfield  {title} {\bibinfo {title} {Effect of adhesion
  geometry and rigidity on cellular force distributions},\ }\href
  {https://doi.org/10.1103/PhysRevLett.103.048101} {\bibfield  {journal}
  {\bibinfo  {journal} {Phys. Rev. Lett.}\ }\textbf {\bibinfo {volume} {103}},\
  \bibinfo {pages} {048101} (\bibinfo {year} {2009})}\BibitemShut {NoStop}%
\bibitem [{\citenamefont {Gardel}\ and\ \citenamefont
  {Schwarz}(2010)}]{gardel2010cell}%
  \BibitemOpen
  \bibfield  {author} {\bibinfo {author} {\bibfnamefont {M.}~\bibnamefont
  {Gardel}}\ and\ \bibinfo {author} {\bibfnamefont {U.~S.}\ \bibnamefont
  {Schwarz}},\ }\bibfield  {title} {\bibinfo {title} {Cell--substrate
  interactions},\ }\href {https://doi.org/10.1088/0953-8984/22/19/190301}
  {\bibfield  {journal} {\bibinfo  {journal} {J. Phys.: Condens. Matter}\
  }\textbf {\bibinfo {volume} {22}},\ \bibinfo {pages} {190301} (\bibinfo
  {year} {2010})}\BibitemShut {NoStop}%
\bibitem [{\citenamefont {Guthardt~Torres}\ \emph {et~al.}(2012)\citenamefont
  {Guthardt~Torres}, \citenamefont {Bischofs},\ and\ \citenamefont
  {Schwarz}}]{guthardt2012contractile}%
  \BibitemOpen
  \bibfield  {author} {\bibinfo {author} {\bibfnamefont {P.}~\bibnamefont
  {Guthardt~Torres}}, \bibinfo {author} {\bibfnamefont {I.~B.}\ \bibnamefont
  {Bischofs}},\ and\ \bibinfo {author} {\bibfnamefont {U.~S.}\ \bibnamefont
  {Schwarz}},\ }\bibfield  {title} {\bibinfo {title} {Contractile network
  models for adherent cells},\ }\href
  {https://doi.org/10.1103/PhysRevE.85.011913} {\bibfield  {journal} {\bibinfo
  {journal} {Phys. Rev. E}\ }\textbf {\bibinfo {volume} {85}},\ \bibinfo
  {pages} {011913} (\bibinfo {year} {2012})}\BibitemShut {NoStop}%
\bibitem [{\citenamefont {Noerr}\ \emph {et~al.}(2023)\citenamefont {Noerr},
  \citenamefont {Zamora~Alvarado}, \citenamefont {Golnaraghi}, \citenamefont
  {McCloskey}, \citenamefont {Gopinathan},\ and\ \citenamefont
  {Dasbiswas}}]{Noerr2024}%
  \BibitemOpen
  \bibfield  {author} {\bibinfo {author} {\bibfnamefont {P.~S.}\ \bibnamefont
  {Noerr}}, \bibinfo {author} {\bibfnamefont {J.~E.}\ \bibnamefont
  {Zamora~Alvarado}}, \bibinfo {author} {\bibfnamefont {F.}~\bibnamefont
  {Golnaraghi}}, \bibinfo {author} {\bibfnamefont {K.~E.}\ \bibnamefont
  {McCloskey}}, \bibinfo {author} {\bibfnamefont {A.}~\bibnamefont
  {Gopinathan}},\ and\ \bibinfo {author} {\bibfnamefont {K.}~\bibnamefont
  {Dasbiswas}},\ }\bibfield  {title} {\bibinfo {title} {Optimal mechanical
  interactions direct multicellular network formation on elastic substrates},\
  }\href {https://doi.org/10.1073/pnas.2301555120} {\bibfield  {journal}
  {\bibinfo  {journal} {Proceedings of the National Academy of Sciences}\
  }\textbf {\bibinfo {volume} {120}},\ \bibinfo {pages} {e2301555120} (\bibinfo
  {year} {2023})}\BibitemShut {NoStop}%
\bibitem [{\citenamefont {Bose}\ \emph {et~al.}(2022)\citenamefont {Bose},
  \citenamefont {Noerr}, \citenamefont {Gopinathan}, \citenamefont {Gopinath},\
  and\ \citenamefont {Dasbiswas}}]{bose2022collective}%
  \BibitemOpen
  \bibfield  {author} {\bibinfo {author} {\bibfnamefont {S.}~\bibnamefont
  {Bose}}, \bibinfo {author} {\bibfnamefont {P.~S.}\ \bibnamefont {Noerr}},
  \bibinfo {author} {\bibfnamefont {A.}~\bibnamefont {Gopinathan}}, \bibinfo
  {author} {\bibfnamefont {A.}~\bibnamefont {Gopinath}},\ and\ \bibinfo
  {author} {\bibfnamefont {K.}~\bibnamefont {Dasbiswas}},\ }\bibfield  {title}
  {\bibinfo {title} {Collective states of active particles with elastic dipolar
  interactions},\ }\href {https://doi.org/10.3389/fphy.2022.876126} {\bibfield
  {journal} {\bibinfo  {journal} {Front. Phys.}\ }\textbf {\bibinfo {volume}
  {10}},\ \bibinfo {pages} {876126} (\bibinfo {year} {2022})}\BibitemShut
  {NoStop}%
\bibitem [{\citenamefont {Bose}\ \emph {et~al.}(2024)\citenamefont {Bose},
  \citenamefont {Wang}, \citenamefont {Xu}, \citenamefont {Gopinath},\ and\
  \citenamefont {Dasbiswas}}]{bose2024elastic}%
  \BibitemOpen
  \bibfield  {author} {\bibinfo {author} {\bibfnamefont {S.}~\bibnamefont
  {Bose}}, \bibinfo {author} {\bibfnamefont {H.}~\bibnamefont {Wang}}, \bibinfo
  {author} {\bibfnamefont {X.}~\bibnamefont {Xu}}, \bibinfo {author}
  {\bibfnamefont {A.}~\bibnamefont {Gopinath}},\ and\ \bibinfo {author}
  {\bibfnamefont {K.}~\bibnamefont {Dasbiswas}},\ }\bibfield  {title} {\bibinfo
  {title} {Elastic interactions compete with persistent cell motility to drive
  durotaxis},\ }\href@noop {} {\bibfield  {journal} {\bibinfo  {journal}
  {Biophys. J.}\ }\textbf {\bibinfo {volume} {123}},\ \bibinfo {pages} {3721}
  (\bibinfo {year} {2024})}\BibitemShut {NoStop}%
\bibitem [{\citenamefont {Kumar}\ \emph {et~al.}(2023)\citenamefont {Kumar},
  \citenamefont {Quint},\ and\ \citenamefont {Dasbiswas}}]{kumar2023range}%
  \BibitemOpen
  \bibfield  {author} {\bibinfo {author} {\bibfnamefont {A.}~\bibnamefont
  {Kumar}}, \bibinfo {author} {\bibfnamefont {D.~A.}\ \bibnamefont {Quint}},\
  and\ \bibinfo {author} {\bibfnamefont {K.}~\bibnamefont {Dasbiswas}},\
  }\bibfield  {title} {\bibinfo {title} {Range and strength of mechanical
  interactions of force dipoles in elastic fiber networks},\ }\href
  {https://doi.org/10.1039/D3SM00381G} {\bibfield  {journal} {\bibinfo
  {journal} {Soft Matter}\ }\textbf {\bibinfo {volume} {19}},\ \bibinfo {pages}
  {5805} (\bibinfo {year} {2023})}\BibitemShut {NoStop}%
\bibitem [{\citenamefont {Gardiner}\ \emph {et~al.}(2015)\citenamefont
  {Gardiner}, \citenamefont {Wong}, \citenamefont {Joldes}, \citenamefont
  {Rich}, \citenamefont {Tan}, \citenamefont {Burgess},\ and\ \citenamefont
  {Smith}}]{gardiner2015discrete}%
  \BibitemOpen
  \bibfield  {author} {\bibinfo {author} {\bibfnamefont {B.~S.}\ \bibnamefont
  {Gardiner}}, \bibinfo {author} {\bibfnamefont {K.~K.~L.}\ \bibnamefont
  {Wong}}, \bibinfo {author} {\bibfnamefont {G.~R.}\ \bibnamefont {Joldes}},
  \bibinfo {author} {\bibfnamefont {A.~J.}\ \bibnamefont {Rich}}, \bibinfo
  {author} {\bibfnamefont {C.~W.}\ \bibnamefont {Tan}}, \bibinfo {author}
  {\bibfnamefont {A.~W.}\ \bibnamefont {Burgess}},\ and\ \bibinfo {author}
  {\bibfnamefont {D.~W.}\ \bibnamefont {Smith}},\ }\bibfield  {title} {\bibinfo
  {title} {Discrete element framework for modelling extracellular matrix,
  deformable cells and subcellular components},\ }\href
  {https://doi.org/10.1371/journal.pcbi.1004544} {\bibfield  {journal}
  {\bibinfo  {journal} {PLoS Comput. Biol.}\ }\textbf {\bibinfo {volume}
  {11}},\ \bibinfo {pages} {e1004544} (\bibinfo {year} {2015})}\BibitemShut
  {NoStop}%
\bibitem [{\citenamefont {Metzcar}\ \emph {et~al.}(2022)\citenamefont
  {Metzcar}, \citenamefont {Duggan}, \citenamefont {Fischer}, \citenamefont
  {Murphy}, \citenamefont {Heiland},\ and\ \citenamefont
  {Macklin}}]{metzcar2022simple}%
  \BibitemOpen
  \bibfield  {author} {\bibinfo {author} {\bibfnamefont {J.}~\bibnamefont
  {Metzcar}}, \bibinfo {author} {\bibfnamefont {B.~S.}\ \bibnamefont {Duggan}},
  \bibinfo {author} {\bibfnamefont {B.}~\bibnamefont {Fischer}}, \bibinfo
  {author} {\bibfnamefont {M.}~\bibnamefont {Murphy}}, \bibinfo {author}
  {\bibfnamefont {R.}~\bibnamefont {Heiland}},\ and\ \bibinfo {author}
  {\bibfnamefont {P.}~\bibnamefont {Macklin}},\ }\bibfield  {title} {\bibinfo
  {title} {A simple framework for agent-based modeling with extracellular
  matrix},\ }\href {https://doi.org/10.1101/2022.11.21.514608} {\bibfield
  {journal} {\bibinfo  {journal} {bioRxiv}\ ,\ \bibinfo {pages}
  {2022.11.21.514608}} (\bibinfo {year} {2022})}\BibitemShut {NoStop}%
\bibitem [{\citenamefont {Arellano-Tint{\'o}}\ \emph
  {et~al.}(2025)\citenamefont {Arellano-Tint{\'o}}, \citenamefont {Stepanova},
  \citenamefont {Byrne}, \citenamefont {Maini},\ and\ \citenamefont
  {Alarc{\'o}n}}]{arellano2025multiscale}%
  \BibitemOpen
  \bibfield  {author} {\bibinfo {author} {\bibfnamefont {J.}~\bibnamefont
  {Arellano-Tint{\'o}}}, \bibinfo {author} {\bibfnamefont {D.}~\bibnamefont
  {Stepanova}}, \bibinfo {author} {\bibfnamefont {H.~M.}\ \bibnamefont
  {Byrne}}, \bibinfo {author} {\bibfnamefont {P.~K.}\ \bibnamefont {Maini}},\
  and\ \bibinfo {author} {\bibfnamefont {T.}~\bibnamefont {Alarc{\'o}n}},\
  }\bibfield  {title} {\bibinfo {title} {Multiscale modelling shows how
  cell-ecm interactions impact ecm fibre alignment and cell detachment},\
  }\href {https://doi.org/10.1371/journal.pcbi.1012698} {\bibfield  {journal}
  {\bibinfo  {journal} {PLOS Computational Biology}\ }\textbf {\bibinfo
  {volume} {21}},\ \bibinfo {pages} {e1012698} (\bibinfo {year}
  {2025})}\BibitemShut {NoStop}%
\bibitem [{\citenamefont {van Oers}\ \emph {et~al.}(2014)\citenamefont {van
  Oers}, \citenamefont {Rens}, \citenamefont {LaValley}, \citenamefont
  {Reinhart-King},\ and\ \citenamefont {Merks}}]{vanoers2014mechanical}%
  \BibitemOpen
  \bibfield  {author} {\bibinfo {author} {\bibfnamefont {R.~F.~M.}\
  \bibnamefont {van Oers}}, \bibinfo {author} {\bibfnamefont {E.~G.}\
  \bibnamefont {Rens}}, \bibinfo {author} {\bibfnamefont {D.~J.}\ \bibnamefont
  {LaValley}}, \bibinfo {author} {\bibfnamefont {C.~A.}\ \bibnamefont
  {Reinhart-King}},\ and\ \bibinfo {author} {\bibfnamefont {R.~M.~H.}\
  \bibnamefont {Merks}},\ }\bibfield  {title} {\bibinfo {title} {Mechanical
  cell-matrix feedback explains pairwise and collective endothelial cell
  behavior in vitro},\ }\href {https://doi.org/10.1371/journal.pcbi.1003774}
  {\bibfield  {journal} {\bibinfo  {journal} {PLoS Comput. Biol.}\ }\textbf
  {\bibinfo {volume} {10}},\ \bibinfo {pages} {e1003774} (\bibinfo {year}
  {2014})}\BibitemShut {NoStop}%
\bibitem [{\citenamefont {Rens}\ and\ \citenamefont
  {Merks}(2020)}]{rens2020cell}%
  \BibitemOpen
  \bibfield  {author} {\bibinfo {author} {\bibfnamefont {E.~G.}\ \bibnamefont
  {Rens}}\ and\ \bibinfo {author} {\bibfnamefont {R.~M.~H.}\ \bibnamefont
  {Merks}},\ }\bibfield  {title} {\bibinfo {title} {Cell shape and durotaxis
  explained from cell-extracellular matrix forces and focal adhesion
  dynamics},\ }\href {https://doi.org/10.1016/j.isci.2020.101488} {\bibfield
  {journal} {\bibinfo  {journal} {iScience}\ }\textbf {\bibinfo {volume}
  {23}},\ \bibinfo {pages} {101488} (\bibinfo {year} {2020})}\BibitemShut
  {NoStop}%
\bibitem [{\citenamefont {Graner}\ and\ \citenamefont
  {Glazier}(1992)}]{graner1992potts}%
  \BibitemOpen
  \bibfield  {author} {\bibinfo {author} {\bibfnamefont {F.}~\bibnamefont
  {Graner}}\ and\ \bibinfo {author} {\bibfnamefont {J.~A.}\ \bibnamefont
  {Glazier}},\ }\bibfield  {title} {\bibinfo {title} {Simulation of biological
  cell sorting using a two-dimensional extended potts model},\ }\href
  {https://doi.org/10.1103/PhysRevLett.69.2013} {\bibfield  {journal} {\bibinfo
   {journal} {Physical Review Letters}\ }\textbf {\bibinfo {volume} {69}},\
  \bibinfo {pages} {2013} (\bibinfo {year} {1992})}\BibitemShut {NoStop}%
\bibitem [{\citenamefont {Kabla}(2012)}]{kabla2012collective}%
  \BibitemOpen
  \bibfield  {author} {\bibinfo {author} {\bibfnamefont {A.~J.}\ \bibnamefont
  {Kabla}},\ }\bibfield  {title} {\bibinfo {title} {Collective cell migration:
  Leadership, invasion and segregation},\ }\href
  {https://doi.org/10.1098/rsif.2012.0448} {\bibfield  {journal} {\bibinfo
  {journal} {Journal of the Royal Society Interface}\ }\textbf {\bibinfo
  {volume} {9}},\ \bibinfo {pages} {3268} (\bibinfo {year} {2012})}\BibitemShut
  {NoStop}%
\bibitem [{\citenamefont {Farhadifar}\ \emph {et~al.}(2007)\citenamefont
  {Farhadifar}, \citenamefont {Röper}, \citenamefont {Aigouy}, \citenamefont
  {Eaton},\ and\ \citenamefont {Jülicher}}]{Farhadifar2007}%
  \BibitemOpen
  \bibfield  {author} {\bibinfo {author} {\bibfnamefont {R.}~\bibnamefont
  {Farhadifar}}, \bibinfo {author} {\bibfnamefont {J.-C.}\ \bibnamefont
  {Röper}}, \bibinfo {author} {\bibfnamefont {B.}~\bibnamefont {Aigouy}},
  \bibinfo {author} {\bibfnamefont {S.}~\bibnamefont {Eaton}},\ and\ \bibinfo
  {author} {\bibfnamefont {F.}~\bibnamefont {Jülicher}},\ }\bibfield  {title}
  {\bibinfo {title} {The influence of cell mechanics, cell--cell interactions,
  and proliferation on epithelial packing},\ }\href
  {https://doi.org/10.1016/j.cub.2007.11.049} {\bibfield  {journal} {\bibinfo
  {journal} {Current Biology}\ }\textbf {\bibinfo {volume} {17}},\ \bibinfo
  {pages} {2095} (\bibinfo {year} {2007})}\BibitemShut {NoStop}%
\bibitem [{\citenamefont {Staple}\ \emph {et~al.}(2010)\citenamefont {Staple},
  \citenamefont {Farhadifar}, \citenamefont {Röper}, \citenamefont {Aigouy},
  \citenamefont {Eaton},\ and\ \citenamefont
  {Jülicher}}]{staple2010mechanics}%
  \BibitemOpen
  \bibfield  {author} {\bibinfo {author} {\bibfnamefont {D.~B.}\ \bibnamefont
  {Staple}}, \bibinfo {author} {\bibfnamefont {R.}~\bibnamefont {Farhadifar}},
  \bibinfo {author} {\bibfnamefont {J.-C.}\ \bibnamefont {Röper}}, \bibinfo
  {author} {\bibfnamefont {B.}~\bibnamefont {Aigouy}}, \bibinfo {author}
  {\bibfnamefont {S.}~\bibnamefont {Eaton}},\ and\ \bibinfo {author}
  {\bibfnamefont {F.}~\bibnamefont {Jülicher}},\ }\bibfield  {title} {\bibinfo
  {title} {Mechanics and remodelling of cell packings in epithelia},\ }\href
  {https://doi.org/10.1140/epje/i2010-10677-0} {\bibfield  {journal} {\bibinfo
  {journal} {European Physical Journal E}\ }\textbf {\bibinfo {volume} {33}},\
  \bibinfo {pages} {117} (\bibinfo {year} {2010})}\BibitemShut {NoStop}%
\bibitem [{\citenamefont {Bi}\ \emph {et~al.}(2015)\citenamefont {Bi},
  \citenamefont {Lopez}, \citenamefont {Schwarz},\ and\ \citenamefont
  {Manning}}]{Bi2015}%
  \BibitemOpen
  \bibfield  {author} {\bibinfo {author} {\bibfnamefont {D.}~\bibnamefont
  {Bi}}, \bibinfo {author} {\bibfnamefont {J.~H.}\ \bibnamefont {Lopez}},
  \bibinfo {author} {\bibfnamefont {J.~M.}\ \bibnamefont {Schwarz}},\ and\
  \bibinfo {author} {\bibfnamefont {M.~L.}\ \bibnamefont {Manning}},\
  }\bibfield  {title} {\bibinfo {title} {A density-independent rigidity
  transition in biological tissues},\ }\href
  {https://doi.org/10.1038/nphys3471} {\bibfield  {journal} {\bibinfo
  {journal} {Nature Physics}\ }\textbf {\bibinfo {volume} {11}},\ \bibinfo
  {pages} {1074} (\bibinfo {year} {2015})}\BibitemShut {NoStop}%
\bibitem [{\citenamefont {Bi}\ \emph {et~al.}(2016)\citenamefont {Bi},
  \citenamefont {Yang}, \citenamefont {Marchetti},\ and\ \citenamefont
  {Manning}}]{Bi2016}%
  \BibitemOpen
  \bibfield  {author} {\bibinfo {author} {\bibfnamefont {D.}~\bibnamefont
  {Bi}}, \bibinfo {author} {\bibfnamefont {X.}~\bibnamefont {Yang}}, \bibinfo
  {author} {\bibfnamefont {M.~C.}\ \bibnamefont {Marchetti}},\ and\ \bibinfo
  {author} {\bibfnamefont {M.~L.}\ \bibnamefont {Manning}},\ }\bibfield
  {title} {\bibinfo {title} {Motility-driven glass and jamming transitions in
  biological tissues},\ }\href {https://doi.org/10.1103/PhysRevX.6.021011}
  {\bibfield  {journal} {\bibinfo  {journal} {Physical Review X}\ }\textbf
  {\bibinfo {volume} {6}},\ \bibinfo {pages} {021011} (\bibinfo {year}
  {2016})}\BibitemShut {NoStop}%
\bibitem [{\citenamefont {Palmieri}\ \emph {et~al.}(2015)\citenamefont
  {Palmieri}, \citenamefont {Bresler}, \citenamefont {Wirtz},\ and\
  \citenamefont {Grant}}]{palmieri2015multiple}%
  \BibitemOpen
  \bibfield  {author} {\bibinfo {author} {\bibfnamefont {B.}~\bibnamefont
  {Palmieri}}, \bibinfo {author} {\bibfnamefont {Y.}~\bibnamefont {Bresler}},
  \bibinfo {author} {\bibfnamefont {D.}~\bibnamefont {Wirtz}},\ and\ \bibinfo
  {author} {\bibfnamefont {M.}~\bibnamefont {Grant}},\ }\bibfield  {title}
  {\bibinfo {title} {Multiple scale model for cell migration in monolayers:
  Elastic mismatch between cells enhances motility},\ }\href
  {https://doi.org/10.1038/srep11745} {\bibfield  {journal} {\bibinfo
  {journal} {Scientific Reports}\ }\textbf {\bibinfo {volume} {5}},\ \bibinfo
  {pages} {11745} (\bibinfo {year} {2015})}\BibitemShut {NoStop}%
\bibitem [{\citenamefont {Nonomura}(2012)}]{nonomura2012phasefield}%
  \BibitemOpen
  \bibfield  {author} {\bibinfo {author} {\bibfnamefont {M.}~\bibnamefont
  {Nonomura}},\ }\bibfield  {title} {\bibinfo {title} {Study on multicellular
  systems using a phase field model},\ }\href
  {https://doi.org/10.1371/journal.pone.0033501} {\bibfield  {journal}
  {\bibinfo  {journal} {PLoS ONE}\ }\textbf {\bibinfo {volume} {7}},\ \bibinfo
  {pages} {e33501} (\bibinfo {year} {2012})}\BibitemShut {NoStop}%
\bibitem [{\citenamefont {Szab{\'o}}\ \emph {et~al.}(2006)\citenamefont
  {Szab{\'o}}, \citenamefont {Sz{\"o}ll{\"o}si}, \citenamefont {G{\"o}nci},
  \citenamefont {Jur{\'a}nyi}, \citenamefont {Selmeczi},\ and\ \citenamefont
  {Vicsek}}]{Szabo2006}%
  \BibitemOpen
  \bibfield  {author} {\bibinfo {author} {\bibfnamefont {B.}~\bibnamefont
  {Szab{\'o}}}, \bibinfo {author} {\bibfnamefont {G.~J.}\ \bibnamefont
  {Sz{\"o}ll{\"o}si}}, \bibinfo {author} {\bibfnamefont {B.}~\bibnamefont
  {G{\"o}nci}}, \bibinfo {author} {\bibfnamefont {Z.}~\bibnamefont
  {Jur{\'a}nyi}}, \bibinfo {author} {\bibfnamefont {D.}~\bibnamefont
  {Selmeczi}},\ and\ \bibinfo {author} {\bibfnamefont {T.}~\bibnamefont
  {Vicsek}},\ }\bibfield  {title} {\bibinfo {title} {Phase transition in the
  collective migration of tissue cells: Experiment and model},\ }\href
  {https://doi.org/10.1103/PhysRevE.74.061908} {\bibfield  {journal} {\bibinfo
  {journal} {Physical Review E}\ }\textbf {\bibinfo {volume} {74}},\ \bibinfo
  {pages} {061908} (\bibinfo {year} {2006})}\BibitemShut {NoStop}%
\bibitem [{\citenamefont {Henkes}\ \emph {et~al.}(2011)\citenamefont {Henkes},
  \citenamefont {Fily},\ and\ \citenamefont {Marchetti}}]{Henkes2011}%
  \BibitemOpen
  \bibfield  {author} {\bibinfo {author} {\bibfnamefont {S.}~\bibnamefont
  {Henkes}}, \bibinfo {author} {\bibfnamefont {Y.}~\bibnamefont {Fily}},\ and\
  \bibinfo {author} {\bibfnamefont {M.~C.}\ \bibnamefont {Marchetti}},\
  }\bibfield  {title} {\bibinfo {title} {Active jamming: Self-propelled soft
  particles at high density},\ }\href
  {https://doi.org/10.1103/PhysRevE.84.040301} {\bibfield  {journal} {\bibinfo
  {journal} {Physical Review E}\ }\textbf {\bibinfo {volume} {84}},\ \bibinfo
  {pages} {040301(R)} (\bibinfo {year} {2011})}\BibitemShut {NoStop}%
\bibitem [{\citenamefont {Basan}\ \emph {et~al.}(2013)\citenamefont {Basan},
  \citenamefont {Elgeti}, \citenamefont {Hannezo}, \citenamefont {Rappel},\
  and\ \citenamefont {Levine}}]{Basan2013}%
  \BibitemOpen
  \bibfield  {author} {\bibinfo {author} {\bibfnamefont {M.}~\bibnamefont
  {Basan}}, \bibinfo {author} {\bibfnamefont {J.}~\bibnamefont {Elgeti}},
  \bibinfo {author} {\bibfnamefont {E.}~\bibnamefont {Hannezo}}, \bibinfo
  {author} {\bibfnamefont {W.-J.}\ \bibnamefont {Rappel}},\ and\ \bibinfo
  {author} {\bibfnamefont {H.}~\bibnamefont {Levine}},\ }\bibfield  {title}
  {\bibinfo {title} {Alignment of cellular motility forces with tissue flow as
  a mechanism for efficient wound healing},\ }\href
  {https://doi.org/10.1073/pnas.1219937110} {\bibfield  {journal} {\bibinfo
  {journal} {Proceedings of the National Academy of Sciences}\ }\textbf
  {\bibinfo {volume} {110}},\ \bibinfo {pages} {2452} (\bibinfo {year}
  {2013})}\BibitemShut {NoStop}%
\bibitem [{\citenamefont {Sep{\'u}lveda}\ \emph {et~al.}(2013)\citenamefont
  {Sep{\'u}lveda}, \citenamefont {Petitjean}, \citenamefont {Cochet},
  \citenamefont {Grasland-Mongrain}, \citenamefont {Silberzan},\ and\
  \citenamefont {Hakim}}]{Sepulveda2013}%
  \BibitemOpen
  \bibfield  {author} {\bibinfo {author} {\bibfnamefont {N.}~\bibnamefont
  {Sep{\'u}lveda}}, \bibinfo {author} {\bibfnamefont {L.}~\bibnamefont
  {Petitjean}}, \bibinfo {author} {\bibfnamefont {O.}~\bibnamefont {Cochet}},
  \bibinfo {author} {\bibfnamefont {E.}~\bibnamefont {Grasland-Mongrain}},
  \bibinfo {author} {\bibfnamefont {P.}~\bibnamefont {Silberzan}},\ and\
  \bibinfo {author} {\bibfnamefont {V.}~\bibnamefont {Hakim}},\ }\bibfield
  {title} {\bibinfo {title} {Collective cell motion in an epithelial sheet can
  be quantitatively described by a stochastic interacting particle model},\
  }\href {https://doi.org/10.1371/journal.pcbi.1002944} {\bibfield  {journal}
  {\bibinfo  {journal} {PLoS Computational Biology}\ }\textbf {\bibinfo
  {volume} {9}},\ \bibinfo {pages} {e1002944} (\bibinfo {year}
  {2013})}\BibitemShut {NoStop}%
\bibitem [{\citenamefont {Dutta}\ \emph {et~al.}(2019)\citenamefont {Dutta},
  \citenamefont {Djabrayan}, \citenamefont {Torquato}, \citenamefont
  {Shvartsman},\ and\ \citenamefont {Krajnc}}]{dutta2019self}%
  \BibitemOpen
  \bibfield  {author} {\bibinfo {author} {\bibfnamefont {S.}~\bibnamefont
  {Dutta}}, \bibinfo {author} {\bibfnamefont {N.~J.-V.}\ \bibnamefont
  {Djabrayan}}, \bibinfo {author} {\bibfnamefont {S.}~\bibnamefont {Torquato}},
  \bibinfo {author} {\bibfnamefont {S.~Y.}\ \bibnamefont {Shvartsman}},\ and\
  \bibinfo {author} {\bibfnamefont {M.}~\bibnamefont {Krajnc}},\ }\bibfield
  {title} {\bibinfo {title} {Self-similar dynamics of nuclear packing in the
  early \textit{Drosophila} embryo},\ }\href
  {https://doi.org/10.1016/j.bpj.2019.07.009} {\bibfield  {journal} {\bibinfo
  {journal} {Biophysical Journal}\ }\textbf {\bibinfo {volume} {117}},\
  \bibinfo {pages} {743} (\bibinfo {year} {2019})}\BibitemShut {NoStop}%
\bibitem [{\citenamefont {Das}\ \emph {et~al.}(2025)\citenamefont {Das},
  \citenamefont {Sreepadmanabh}, \citenamefont {Parashar}, \citenamefont
  {Bhattacharjee},\ and\ \citenamefont {Dutta}}]{das2025biophysical}%
  \BibitemOpen
  \bibfield  {author} {\bibinfo {author} {\bibfnamefont {S.}~\bibnamefont
  {Das}}, \bibinfo {author} {\bibfnamefont {M.}~\bibnamefont {Sreepadmanabh}},
  \bibinfo {author} {\bibfnamefont {D.}~\bibnamefont {Parashar}}, \bibinfo
  {author} {\bibfnamefont {T.}~\bibnamefont {Bhattacharjee}},\ and\ \bibinfo
  {author} {\bibfnamefont {S.}~\bibnamefont {Dutta}},\ }\bibfield  {title}
  {\bibinfo {title} {Biophysical design space for cellular self-assembly and
  dynamics},\ }\bibfield  {journal} {\bibinfo  {journal} {bioRxiv}\ }\href
  {https://doi.org/10.1101/2025.11.13.688226} {10.1101/2025.11.13.688226}
  (\bibinfo {year} {2025})\BibitemShut {NoStop}%
\bibitem [{\citenamefont {Ghosh}\ \emph {et~al.}(2026)\citenamefont {Ghosh},
  \citenamefont {Bhattacharjee},\ and\ \citenamefont
  {Dutta}}]{ghosh2026contact}%
  \BibitemOpen
  \bibfield  {author} {\bibinfo {author} {\bibfnamefont {J.}~\bibnamefont
  {Ghosh}}, \bibinfo {author} {\bibfnamefont {T.}~\bibnamefont
  {Bhattacharjee}},\ and\ \bibinfo {author} {\bibfnamefont {S.}~\bibnamefont
  {Dutta}},\ }\bibfield  {title} {\bibinfo {title} {Modeling dynamics of
  contact inhibition of proliferation and structural order in a confluent
  epithelium},\ }\bibfield  {journal} {\bibinfo  {journal} {bioRxiv}\ }\href
  {https://doi.org/10.64898/2026.08.26.747344} {10.64898/2026.08.26.747344}
  (\bibinfo {year} {2026})\BibitemShut {NoStop}%
\bibitem [{\citenamefont {Balberg}\ \emph {et~al.}(1984)\citenamefont
  {Balberg}, \citenamefont {Anderson}, \citenamefont {Alexander},\ and\
  \citenamefont {Wagner}}]{balberg1984excluded}%
  \BibitemOpen
  \bibfield  {author} {\bibinfo {author} {\bibfnamefont {I.}~\bibnamefont
  {Balberg}}, \bibinfo {author} {\bibfnamefont {C.}~\bibnamefont {Anderson}},
  \bibinfo {author} {\bibfnamefont {S.}~\bibnamefont {Alexander}},\ and\
  \bibinfo {author} {\bibfnamefont {N.}~\bibnamefont {Wagner}},\ }\bibfield
  {title} {\bibinfo {title} {Excluded volume and its relation to the onset of
  percolation},\ }\href@noop {} {\bibfield  {journal} {\bibinfo  {journal}
  {Physical review B}\ }\textbf {\bibinfo {volume} {30}},\ \bibinfo {pages}
  {3933} (\bibinfo {year} {1984})}\BibitemShut {NoStop}%
\bibitem [{\citenamefont {Xia}\ and\ \citenamefont
  {Thorpe}(1988)}]{xia1988percolation}%
  \BibitemOpen
  \bibfield  {author} {\bibinfo {author} {\bibfnamefont {W.}~\bibnamefont
  {Xia}}\ and\ \bibinfo {author} {\bibfnamefont {M.}~\bibnamefont {Thorpe}},\
  }\bibfield  {title} {\bibinfo {title} {Percolation properties of random
  ellipses},\ }\href@noop {} {\bibfield  {journal} {\bibinfo  {journal}
  {Physical Review A}\ }\textbf {\bibinfo {volume} {38}},\ \bibinfo {pages}
  {2650} (\bibinfo {year} {1988})}\BibitemShut {NoStop}%
\bibitem [{\citenamefont {Onsager}(1949)}]{onsager1949effects}%
  \BibitemOpen
  \bibfield  {author} {\bibinfo {author} {\bibfnamefont {L.}~\bibnamefont
  {Onsager}},\ }\bibfield  {title} {\bibinfo {title} {The effects of shape on
  the interaction of colloidal particles},\ }\href
  {https://doi.org/10.1111/j.1749-6632.1949.tb27296.x} {\bibfield  {journal}
  {\bibinfo  {journal} {Annals of the New York Academy of Sciences}\ }\textbf
  {\bibinfo {volume} {51}},\ \bibinfo {pages} {627} (\bibinfo {year}
  {1949})}\BibitemShut {NoStop}%
\bibitem [{\citenamefont {Bates}\ and\ \citenamefont
  {Frenkel}(2000)}]{bates2000phase}%
  \BibitemOpen
  \bibfield  {author} {\bibinfo {author} {\bibfnamefont {M.~A.}\ \bibnamefont
  {Bates}}\ and\ \bibinfo {author} {\bibfnamefont {D.}~\bibnamefont
  {Frenkel}},\ }\bibfield  {title} {\bibinfo {title} {Phase behavior of
  two-dimensional hard rod fluids},\ }\href {https://doi.org/10.1063/1.481637}
  {\bibfield  {journal} {\bibinfo  {journal} {The Journal of Chemical Physics}\
  }\textbf {\bibinfo {volume} {112}},\ \bibinfo {pages} {10034} (\bibinfo
  {year} {2000})}\BibitemShut {NoStop}%
\bibitem [{\citenamefont {van~der Kooij}\ \emph {et~al.}(2000)\citenamefont
  {van~der Kooij}, \citenamefont {Kassapidou},\ and\ \citenamefont
  {Lekkerkerker}}]{vanderkooij2000liquid}%
  \BibitemOpen
  \bibfield  {author} {\bibinfo {author} {\bibfnamefont {F.~M.}\ \bibnamefont
  {van~der Kooij}}, \bibinfo {author} {\bibfnamefont {K.}~\bibnamefont
  {Kassapidou}},\ and\ \bibinfo {author} {\bibfnamefont {H.~N.~W.}\
  \bibnamefont {Lekkerkerker}},\ }\bibfield  {title} {\bibinfo {title} {Liquid
  crystal phase transitions in suspensions of polydisperse plate-like
  particles},\ }\href {https://doi.org/10.1038/35022535} {\bibfield  {journal}
  {\bibinfo  {journal} {Nature}\ }\textbf {\bibinfo {volume} {406}},\ \bibinfo
  {pages} {868} (\bibinfo {year} {2000})}\BibitemShut {NoStop}%
\bibitem [{\citenamefont {Zheng}\ \emph {et~al.}(2011)\citenamefont {Zheng},
  \citenamefont {Wang},\ and\ \citenamefont {Han}}]{zheng2011glass}%
  \BibitemOpen
  \bibfield  {author} {\bibinfo {author} {\bibfnamefont {Z.}~\bibnamefont
  {Zheng}}, \bibinfo {author} {\bibfnamefont {F.}~\bibnamefont {Wang}},\ and\
  \bibinfo {author} {\bibfnamefont {Y.}~\bibnamefont {Han}},\ }\bibfield
  {title} {\bibinfo {title} {Glass transitions in quasi-two-dimensional
  suspensions of colloidal ellipsoids},\ }\href
  {https://doi.org/10.1103/PhysRevLett.107.065702} {\bibfield  {journal}
  {\bibinfo  {journal} {Phys. Rev. Lett.}\ }\textbf {\bibinfo {volume} {107}},\
  \bibinfo {pages} {065702} (\bibinfo {year} {2011})}\BibitemShut {NoStop}%
\bibitem [{\citenamefont {Shi}\ \emph {et~al.}(2026)\citenamefont {Shi},
  \citenamefont {Feng},\ and\ \citenamefont {Zhang}}]{Shi2026}%
  \BibitemOpen
  \bibfield  {author} {\bibinfo {author} {\bibfnamefont {X.}~\bibnamefont
  {Shi}}, \bibinfo {author} {\bibfnamefont {L.}~\bibnamefont {Feng}},\ and\
  \bibinfo {author} {\bibfnamefont {S.}~\bibnamefont {Zhang}},\ }\bibfield
  {title} {\bibinfo {title} {Static mechanical stretch induces collective
  alignment of {C2C12} myoblasts},\ }\bibfield  {journal} {\bibinfo  {journal}
  {Acta Biomater.}\ }\href {https://doi.org/10.1016/j.actbio.2026.03.015}
  {10.1016/j.actbio.2026.03.015} (\bibinfo {year} {2026})\BibitemShut {NoStop}%
\bibitem [{\citenamefont {Angelini}\ \emph {et~al.}(2011)\citenamefont
  {Angelini}, \citenamefont {Hannezo}, \citenamefont {Trepat}, \citenamefont
  {Marquez}, \citenamefont {Fredberg},\ and\ \citenamefont
  {Weitz}}]{angelini2011glass}%
  \BibitemOpen
  \bibfield  {author} {\bibinfo {author} {\bibfnamefont {T.~E.}\ \bibnamefont
  {Angelini}}, \bibinfo {author} {\bibfnamefont {E.}~\bibnamefont {Hannezo}},
  \bibinfo {author} {\bibfnamefont {X.}~\bibnamefont {Trepat}}, \bibinfo
  {author} {\bibfnamefont {M.}~\bibnamefont {Marquez}}, \bibinfo {author}
  {\bibfnamefont {J.~J.}\ \bibnamefont {Fredberg}},\ and\ \bibinfo {author}
  {\bibfnamefont {D.~A.}\ \bibnamefont {Weitz}},\ }\bibfield  {title} {\bibinfo
  {title} {Glass-like dynamics of collective cell migration},\ }\href
  {https://doi.org/10.1073/pnas.1010059108} {\bibfield  {journal} {\bibinfo
  {journal} {Proceedings of the National Academy of Sciences}\ }\textbf
  {\bibinfo {volume} {108}},\ \bibinfo {pages} {4714} (\bibinfo {year}
  {2011})}\BibitemShut {NoStop}%
\bibitem [{\citenamefont {Kemkemer}\ \emph {et~al.}(2000)\citenamefont
  {Kemkemer}, \citenamefont {Teichgr{\"a}ber}, \citenamefont
  {Schrank-Kaufmann}, \citenamefont {Kaufmann},\ and\ \citenamefont
  {Gruler}}]{kemkemer2000nematic}%
  \BibitemOpen
  \bibfield  {author} {\bibinfo {author} {\bibfnamefont {R.}~\bibnamefont
  {Kemkemer}}, \bibinfo {author} {\bibfnamefont {V.}~\bibnamefont
  {Teichgr{\"a}ber}}, \bibinfo {author} {\bibfnamefont {S.}~\bibnamefont
  {Schrank-Kaufmann}}, \bibinfo {author} {\bibfnamefont {D.}~\bibnamefont
  {Kaufmann}},\ and\ \bibinfo {author} {\bibfnamefont {H.}~\bibnamefont
  {Gruler}},\ }\bibfield  {title} {\bibinfo {title} {Nematic order-disorder
  state transition in a liquid crystal analogue formed by oriented and
  migrating amoeboid cells},\ }\href {https://doi.org/10.1007/s101890070023}
  {\bibfield  {journal} {\bibinfo  {journal} {Eur. Phys. J. E}\ }\textbf
  {\bibinfo {volume} {3}},\ \bibinfo {pages} {101} (\bibinfo {year}
  {2000})}\BibitemShut {NoStop}%
\bibitem [{\citenamefont {Duclos}\ \emph {et~al.}(2014)\citenamefont {Duclos},
  \citenamefont {Garcia}, \citenamefont {Yevick},\ and\ \citenamefont
  {Silberzan}}]{duclos2014perfect}%
  \BibitemOpen
  \bibfield  {author} {\bibinfo {author} {\bibfnamefont {G.}~\bibnamefont
  {Duclos}}, \bibinfo {author} {\bibfnamefont {S.}~\bibnamefont {Garcia}},
  \bibinfo {author} {\bibfnamefont {H.~G.}\ \bibnamefont {Yevick}},\ and\
  \bibinfo {author} {\bibfnamefont {P.}~\bibnamefont {Silberzan}},\ }\bibfield
  {title} {\bibinfo {title} {Perfect nematic order in confined monolayers of
  spindle-shaped cells},\ }\href {https://doi.org/10.1039/C3SM52323C}
  {\bibfield  {journal} {\bibinfo  {journal} {Soft Matter}\ }\textbf {\bibinfo
  {volume} {10}},\ \bibinfo {pages} {2346} (\bibinfo {year}
  {2014})}\BibitemShut {NoStop}%
\bibitem [{\citenamefont {Chiang}\ \emph {et~al.}(2024)\citenamefont {Chiang},
  \citenamefont {Hopkins}, \citenamefont {Loewe}, \citenamefont {Marchetti},\
  and\ \citenamefont {Marenduzzo}}]{chiang2024intercellular}%
  \BibitemOpen
  \bibfield  {author} {\bibinfo {author} {\bibfnamefont {M.}~\bibnamefont
  {Chiang}}, \bibinfo {author} {\bibfnamefont {A.}~\bibnamefont {Hopkins}},
  \bibinfo {author} {\bibfnamefont {B.}~\bibnamefont {Loewe}}, \bibinfo
  {author} {\bibfnamefont {M.~C.}\ \bibnamefont {Marchetti}},\ and\ \bibinfo
  {author} {\bibfnamefont {D.}~\bibnamefont {Marenduzzo}},\ }\bibfield  {title}
  {\bibinfo {title} {Intercellular friction and motility drive orientational
  order in cell monolayers},\ }\href {https://doi.org/10.1073/pnas.2319310121}
  {\bibfield  {journal} {\bibinfo  {journal} {Proc. Natl. Acad. Sci. U.S.A.}\
  }\textbf {\bibinfo {volume} {121}},\ \bibinfo {pages} {e2319310121} (\bibinfo
  {year} {2024})}\BibitemShut {NoStop}%
\bibitem [{\citenamefont {Gay}\ and\ \citenamefont
  {Berne}(1981)}]{gay1981modification}%
  \BibitemOpen
  \bibfield  {author} {\bibinfo {author} {\bibfnamefont {J.~G.}\ \bibnamefont
  {Gay}}\ and\ \bibinfo {author} {\bibfnamefont {B.~J.}\ \bibnamefont
  {Berne}},\ }\bibfield  {title} {\bibinfo {title} {Modification of the overlap
  potential to mimic a linear site--site potential},\ }\href
  {https://doi.org/10.1063/1.441483} {\bibfield  {journal} {\bibinfo  {journal}
  {J. Chem. Phys.}\ }\textbf {\bibinfo {volume} {74}},\ \bibinfo {pages} {3316}
  (\bibinfo {year} {1981})}\BibitemShut {NoStop}%
\bibitem [{\citenamefont {Serini}\ \emph {et~al.}(2003)\citenamefont {Serini},
  \citenamefont {Ambrosi}, \citenamefont {Giraudo}, \citenamefont {Gamba},
  \citenamefont {Preziosi},\ and\ \citenamefont {Bussolino}}]{Serini2003}%
  \BibitemOpen
  \bibfield  {author} {\bibinfo {author} {\bibfnamefont {G.}~\bibnamefont
  {Serini}}, \bibinfo {author} {\bibfnamefont {D.}~\bibnamefont {Ambrosi}},
  \bibinfo {author} {\bibfnamefont {E.}~\bibnamefont {Giraudo}}, \bibinfo
  {author} {\bibfnamefont {A.}~\bibnamefont {Gamba}}, \bibinfo {author}
  {\bibfnamefont {L.}~\bibnamefont {Preziosi}},\ and\ \bibinfo {author}
  {\bibfnamefont {F.}~\bibnamefont {Bussolino}},\ }\bibfield  {title} {\bibinfo
  {title} {Modeling the early stages of vascular network assembly},\ }\href
  {https://doi.org/10.1093/emboj/cdg176} {\bibfield  {journal} {\bibinfo
  {journal} {The EMBO Journal}\ }\textbf {\bibinfo {volume} {22}},\ \bibinfo
  {pages} {1771} (\bibinfo {year} {2003})}\BibitemShut {NoStop}%
\bibitem [{\citenamefont {Khadpekar}\ and\ \citenamefont
  {Majumder}(2026)}]{khadpekar2026density}%
  \BibitemOpen
  \bibfield  {author} {\bibinfo {author} {\bibfnamefont {A.}~\bibnamefont
  {Khadpekar}}\ and\ \bibinfo {author} {\bibfnamefont {A.}~\bibnamefont
  {Majumder}},\ }\bibfield  {title} {\bibinfo {title} {Density-dependent relay
  converts local pre-strain caused by sub-surface mechanical inhomogeneities
  into long-range cooperative directed cell migration},\ }\href
  {https://doi.org/10.3389/frbis.2026.1974627} {\bibfield  {journal} {\bibinfo
  {journal} {Front. Biophys.}\ }\textbf {\bibinfo {volume} {4}},\ \bibinfo
  {pages} {1974627} (\bibinfo {year} {2026})}\BibitemShut {NoStop}%
\end{thebibliography}%

\clearpage
\onecolumngrid
\setcounter{equation}{0}\setcounter{figure}{0}\setcounter{table}{0}\setcounter{section}{0}
\renewcommand{\theequation}{S\arabic{equation}}
\renewcommand{\thefigure}{S\arabic{figure}}
\renewcommand{\thetable}{S\Roman{table}}
\renewcommand{\thesection}{S\arabic{section}}
\setcounter{secnumdepth}{3}
\renewcommand{\thesubsection}{\thesection.\arabic{subsection}}
\renewcommand{\thesubsubsection}{\thesubsection.\arabic{subsubsection}}
\makeatletter
\renewcommand{\section}{\@startsection{section}{1}{\z@}%
  {3.0ex plus 1ex minus .2ex}{1.5ex plus .2ex}{\normalfont\large\bfseries\raggedright}}
\renewcommand{\subsection}{\@startsection{subsection}{2}{\z@}%
  {2.5ex plus 1ex minus .2ex}{1.0ex plus .2ex}{\normalfont\normalsize\bfseries\raggedright}}
\renewcommand{\subsubsection}{\@startsection{subsubsection}{3}{\z@}%
  {2.0ex plus 1ex minus .2ex}{0.8ex plus .2ex}{\normalfont\normalsize\bfseries\itshape\raggedright}}
\renewcommand{\@seccntformat}[1]{\csname the#1\endcsname\quad}
\def\@hangfrom@section#1#2#3{\@hangfrom{#1#2}#3}%
\def\@hangfroms@section#1#2{#1#2}%
\makeatother
\begin{center}
{\large\bfseries Supplemental Material}\\[4pt]
{\normalsize Modeling matrix-mediated cell assembly uncovers the interplay of shape and packing}\\[2pt]
{\small Anupam Ghosh, Ritesh Kumar Ahirwar, and Sayantan Dutta}
\end{center}
\vspace{1em}

\section{Cell representation and geometry}
\label{si:geometry}

Each cell is a closed, deformable polygon of $N_v=8$ vertices with position
vectors $\{\mathbf{r}_i\}_{i=1}^{N}$, $\mathbf{r}_i=(x_i,y_i)$, ordered
counter-clockwise. Indices are cyclic, $\mathbf{r}_{N+1}\equiv\mathbf{r}_1$ and
$\mathbf{r}_{0}\equiv\mathbf{r}_{N}$. Consecutive vertices are joined by edge
springs, and the closed contour defines the cell area and perimeter that enter
the mechanical energy [Eq.~(1) of the main text].

\paragraph{\textbf{Area (shoelace formula).}}
The signed area of the polygon is computed from the vertex coordinates using
the shoelace formula,
\begin{equation}
A=\frac{1}{2}\sum_{i=1}^{N}\bigl(x_i\,y_{i+1}-x_{i+1}\,y_i\bigr),
\label{si:area}
\end{equation}
which is exact for an arbitrary simple polygon and requires only the ordered
vertex list.

\paragraph{\textbf{Perimeter.}}
The perimeter is the sum of the edge lengths,
\begin{equation}
P=\sum_{i=1}^{N}s_{i,i+1},
\qquad
s_{i,i+1}=\bigl|\mathbf{r}_{i+1}-\mathbf{r}_i\bigr|.
\label{si:perimeter}
\end{equation}

\paragraph{Preferred shape and aspect ratio.}
The reference cell shape is an ellipse of area $A_i$ (the initial cell
area) and aspect ratio $\chi\equiv a/b$, where $a$ and $b$ are the
semi-major and semi-minor axes. Enforcing $\pi a b = A_i$ gives
\begin{equation}
a=\sqrt{\frac{A_i\,\chi}{\pi}},
\qquad
b=\sqrt{\frac{A_i}{\pi\,\chi}} .
\label{si:ellipse}
\end{equation}
The $N$ reference vertices are placed on this ellipse at equal angular
intervals, $\theta_i = 2\pi (i-1)/N$, defining the reference edge lengths
$s^{0}_{i,i+1}$ and the preferred perimeter $P_0=\sum_i s^0_{i,i+1}$ used
in Eq.~(1). Cells are placed with exactly this shape, so a single
parameter $\chi$ controls cell anisotropy. The preferred area $A_0$
entering the area term of Eq.~\eqref{si:Ecell} is set independently and
is smaller than $A_i$ ($\hat A_0=0.75$), which imposes an area-based
contractile bias (Secs.~\ref{si:nondim} and \ref{si:protocol}).

\section{Cell internal energy and explicit forces}
\label{si:forces}

The cell mechanical energy is Eq.~(1) of the main text,
\begin{equation}
E^{\mathrm{cell}}
= \underbrace{\frac{K_a}{2}\bigl(A-A_0\bigr)^2}_{\text{area}}
+ \underbrace{\frac{K_p}{2}\bigl(P-P_0\bigr)^2}_{\text{perimeter}}
+ \underbrace{\frac{K_b}{2}\sum_{i}\bigl|\mathbf{r}_{i+1}-2\mathbf{r}_i+\mathbf{r}_{i-1}\bigr|^2}_{\text{bending}}
+ \underbrace{\frac{K_{edge}}{2}\sum_{i}\bigl(s_{i,i+1}-s^{0}_{i,i+1}\bigr)^2}_{\text{edge}} .
\label{si:Ecell}
\end{equation}
The four terms represent, respectively, the near-incompressibility of the cell,
actomyosin cortical contractility, resistance to boundary bending, and the
elasticity of the cell edges. The internal force on vertex $i$ is the negative
gradient of Eq.~\eqref{si:Ecell},
$\mathbf{F}_i^{\mathrm{int}}=-\partial E_{\mathrm{cell}}/\partial\mathbf{r}_i
=\mathbf{F}_i^{\mathrm{area}}+\mathbf{F}_i^{\mathrm{peri}}+\mathbf{F}_i^{\mathrm{bend}}+\mathbf{F}_i^{\mathrm{edge}}$.
We give each contribution explicitly, since the results depend on their exact
form.

\paragraph{Area force.}
Differentiating the shoelace area \eqref{si:area} with respect to
$\mathbf r_i$ gives a vector perpendicular to the chord joining the two
neighbors of vertex $i$, so that
\begin{equation}
\mathbf{F}_i^{\mathrm{area}}
= -K_a\,(A-A_0)\,\nabla_i A,
\qquad
\nabla_i A=\frac{1}{2}\,\bigl(\mathbf{r}_{i+1}-\mathbf{r}_{i-1}\bigr)\times\hat{\mathbf{z}},
\label{si:Farea}
\end{equation}
where $\hat{\mathbf z}$ is the unit normal to the plane; for counter-clockwise
ordering $\nabla_i A$ points outward.

\paragraph{Perimeter force.}
With $\hat{\mathbf{u}}_{ij}=(\mathbf{r}_i-\mathbf{r}_j)/s_{ij}$ the unit
vector from vertex $j$ to vertex $i$,
\begin{equation}
\mathbf{F}_i^{\mathrm{peri}}
= -K_p\,(P-P_0)\,\nabla_i P,
\qquad
\nabla_i P=\hat{\mathbf{u}}_{i,i-1}+\hat{\mathbf{u}}_{i,i+1}.
\label{si:Fperi}
\end{equation}

\paragraph{Bending force.}
Writing the discrete curvature vector at vertex $j$ as
$\mathbf{c}_j=\mathbf{r}_{j+1}-2\mathbf{r}_j+\mathbf{r}_{j-1}$, the bending
energy couples each vertex to its two nearest neighbors on either side, giving
\begin{equation}
\mathbf{F}_i^{\mathrm{bend}}
= -K_b\bigl(\mathbf{c}_{i-1}-2\,\mathbf{c}_i+\mathbf{c}_{i+1}\bigr).
\label{si:Fbend}
\end{equation}

\paragraph{Edge force.}
Each vertex is connected to its two neighbors $i\pm1$ by Hookean edge springs,
\begin{equation}
\mathbf{F}_i^{\mathrm{edge}}
= -K_{edge}\!\!\sum_{j\in\{i-1,\,i+1\}}\!\!
\bigl(s_{ij}-s^{0}_{ij}\bigr)\,\hat{\mathbf{u}}_{ij}.
\label{si:Fedge}
\end{equation}

\section{Extracellular matrix network}
\label{si:ecm}
The ECM is represented as a two-dimensional triangular lattice of nodes with positions $\{\mathbf{r}^{e}_{\alpha}\}$, joined by identical harmonic springs of stiffness $K_s^{e}$ and rest length $s_e$. We choose the lattice spacing such that it is significantly smaller than the cell size. 
The elastic energy of the network is
\begin{equation}
E^{e}=\frac{K_s^{e}}{2}
\sum_{\langle\alpha,\beta\rangle}
\bigl(|\mathbf{r}^{e}_{\alpha}-\mathbf{r}^{e}_{\beta}|-s_e\bigr)^2,
\label{si:Eecm}
\end{equation}
where the sum runs over all bonded node pairs $\langle\alpha,\beta\rangle$.
Each node obeys an overdamped equation of motion,
\begin{equation}
\gamma_e\,\frac{d\mathbf{r}^{e}_{\alpha}}{dt}
= -K_s^{e}\!\!\sum_{\beta\in\langle\alpha\rangle}\!
\bigl(|\mathbf{r}^{e}_{\alpha}-\mathbf{r}^{e}_{\beta}|-s_e\bigr)\,
\hat{\mathbf{u}}^{e}_{\alpha\beta}
\;+\;\mathbf{F}^{c\text{-}e}_{\alpha},
\label{si:ecm_eom}
\end{equation}
where $\hat{\mathbf{u}}^{e}_{\alpha\beta}
=(\mathbf{r}^{e}_{\alpha}-\mathbf{r}^{e}_{\beta})/|\mathbf{r}^{e}_{\alpha}-\mathbf{r}^{e}_{\beta}|$,
$\gamma_e$ is the ECM node drag coefficient, and $\mathbf{F}^{c\text{-}e}_{\alpha}$
is the force transmitted to node $\alpha$ by cell vertices bound to it
[Eq.~\eqref{si:couple}]. The ECM nodes therefore relax dynamically in response
to the traction applied by the cells, rather than acting as a static
background.

\section{Stochastic cell--ECM adhesion}
\label{si:adhesion}

Cells attach to the ECM through integrin--ligand bonds at focal adhesions,
which form, break, and turn over dynamically~\cite{plotnikov2013guiding,
balaban2001force}. We coarse-grain this process at each cell vertex. At every
bond-refresh event, each cell vertex $i$ may form a bond to an ECM node
$\alpha$ lying within a cutoff radius $r_c$, with probability that decays with
separation,
\begin{equation}
P_{i\alpha}=\exp\!\left(-\frac{|\mathbf{r}_i-\mathbf{r}^{e}_{\alpha}|}{d_0}\right),
\qquad |\mathbf{r}_i-\mathbf{r}^{e}_{\alpha}|<r_c,
\label{si:bind}
\end{equation}
where $d_0$ is a characteristic binding decay length. A uniform random number
$u\in[0,1)$ is drawn for each candidate pair and the bond is created if
$u<P_{i\alpha}$. A vertex binds every node for which the draw succeeds, so
it can carry several bonds at once.

An active bond behaves as a Hookean spring of stiffness $K^{c\text{-}e}$ and
zero rest length, exerting equal and opposite forces on the two partners,
\begin{equation}
\mathbf{F}^{c\text{-}e}_{i}=-K^{c\text{-}e}\bigl(\mathbf{r}_i-\mathbf{r}^{e}_{\alpha}\bigr),
\qquad
\mathbf{F}^{c\text{-}e}_{\alpha}=+K^{c\text{-}e}\bigl(\mathbf{r}_i-\mathbf{r}^{e}_{\alpha}\bigr),
\label{si:couple}
\end{equation}
so that momentum is conserved in the cell--ECM interaction and the traction a
cell applies to the matrix is balanced by the reaction on the cell. Bonds are
refreshed at fixed time intervals $\Delta t_{\mathrm{bond}}$: all existing
cell--ECM bonds are removed and re-sampled according to Eq.~\eqref{si:bind}.
This stochastic turnover reproduces the intermittent, fluctuating character of
real cell--substrate adhesion, while maintaining a sustained mean traction that
allows a cell to deform the matrix persistently. The cell deformation is thereby
transmitted to the ECM, propagates across the elastic network, and is sensed by
distant cells through their own bonds---the biophysical basis of the long-range
mechanical communication studied here.

\section{Steric (excluded-volume) interactions}
\label{si:steric}

Cells are impenetrable, deformable objects, and this excluded-volume
constraint is one of the central mechanical ingredients of the model: the
area and perimeter terms in Eq.~\eqref{si:Ecell} alone do not prevent
boundaries of distinct cells from overlapping, particularly at the high
packing fractions and aspect ratios explored here. Without an explicit
steric interaction, the model would allow unphysical interpenetration
between neighboring cells and would conflate genuine, direct cell--cell
contact with the ECM-mediated coupling of Sec.~\ref{si:adhesion}. We
therefore add two complementary short-range repulsions acting only between
elements belonging to \emph{different} cells: a vertex--vertex repulsion and an
edge--edge repulsion. Their sum is the steric force
$\mathbf{F}_i^{\mathrm{rep}}=\mathbf{F}_i^{\mathrm{rep,vv}}+\mathbf{F}_i^{\mathrm{rep,edge}}$,
which enforces mechanical impenetrability between cells in the equation of
motion, Eq.~\eqref{si:eom_final} (Sec.~\ref{si:nondim}).

\subsection{Vertex--vertex repulsion}
A purely repulsive Weeks--Chandler--Andersen (WCA) potential---the
Lennard--Jones interaction truncated and shifted at its minimum---acts between
vertices of different cells separated by a distance $r$,
\begin{equation}
U_{\mathrm{WCA}}(r)=
\begin{cases}
4\epsilon\!\left[\left(\dfrac{\sigma}{r}\right)^{12}-\left(\dfrac{\sigma}{r}\right)^{6}\right]+\epsilon,
& r<2^{1/6}\sigma,\\[8pt]
0, & r\ge 2^{1/6}\sigma,
\end{cases}
\label{si:wca}
\end{equation}
where $\sigma$ sets the effective steric diameter and $\epsilon$ the repulsion
strength. The corresponding force on vertex $i$ from a neighboring vertex $j$
(of another cell) is
\begin{equation}
\mathbf{F}_{ij}^{\mathrm{rep,vv}}
=\frac{24\epsilon}{r}
\left[2\left(\frac{\sigma}{r}\right)^{12}-\left(\frac{\sigma}{r}\right)^{6}\right]
\hat{\mathbf{r}}_{ij},
\qquad r<2^{1/6}\sigma,
\label{si:wca_force}
\end{equation}
with $\hat{\mathbf{r}}_{ij}=(\mathbf{r}_i-\mathbf{r}_j)/r$ and $r=|\mathbf{r}_i-\mathbf{r}_j|$.
For numerical stability the magnitude of this force is capped at
$F_{\max}=5$. Because the interaction vanishes beyond $2^{1/6}\sigma$, it prevents local
membrane interpenetration while remaining computationally cheap.

\subsection{Edge--edge repulsion}
Vertex--vertex repulsion alone does not preclude boundary crossings between
strongly elongated or deformed cells, whose edges may intersect even when
vertices remain separated. We therefore add an edge--edge repulsion. For every
pair of edges belonging to different cells we compute the minimum
segment-to-segment distance $r$; when $r$ falls below a cutoff
$r_{\mathrm{cut}}$, a linear restoring force is applied,
\begin{equation}
\mathbf{F}_{\mathrm{edge}}=k_{\mathrm{rep}}\,(r_{\mathrm{cut}}-r)\,\hat{\mathbf{n}},
\qquad r<r_{\mathrm{cut}},
\label{si:edge_rep}
\end{equation}
where $k_{\mathrm{rep}}$ is the edge-repulsion stiffness and $\hat{\mathbf{n}}$
is the unit vector joining the midpoints of the two edges. The force acts
only when the midpoints are also closer than $r_{\mathrm{cut}}$, and it is
applied, with opposite signs, to the first vertex of each edge. This interaction acts as a
geometric collision-detection mechanism and is essential for elongated cells at
high density. Together, Eqs.~\eqref{si:wca}--\eqref{si:edge_rep} keep cells
mutually impenetrable and ensure that mechanical signals are transmitted only
through physically meaningful routes (direct contact and ECM-mediated
propagation), improving both numerical stability and biological realism.
This excluded-volume interaction is, together with the ECM-mediated
coupling of Sec.~\ref{si:adhesion}, one of the two central mechanical
ingredients of the model.

\section{Non-dimensionalization of the equations of motion}
\label{si:nondim}

Because tissue-scale reorganization is slow compared with inertial relaxation,
all degrees of freedom evolve in the overdamped limit. The dimensional
equation of motion of a cell vertex is
\begin{equation}
\gamma\,\frac{d\mathbf{r}_i}{dt}
=\mathbf{F}_i^{\mathrm{int}}+\mathbf{F}_i^{c\text{-}e}+\mathbf{F}_i^{\mathrm{rep}},
\label{si:eom_dim}
\end{equation}
with $\gamma$ the cell drag coefficient. We introduce the characteristic length
$L_0=\sqrt{A_i}$, where $A_i$ is the \emph{initial} cell area, i.e. the area at
which cells are placed at the start of the simulation (Sec.~\ref{si:protocol}), a
reference spring stiffness $K_s^{e}$ (set to unity in simulation units), and the
relaxation time
\begin{equation}
\boxed{\;\tau=\frac{\gamma}{K_s^{e}}\;}
\label{si:tau}
\end{equation}
and define dimensionless variables
\begin{equation}
\hat{\mathbf{r}}=\frac{\mathbf{r}}{L_0},\qquad
\hat{t}=\frac{t}{\tau},\qquad
\hat{A}=\frac{A}{L_0^{2}},\qquad
\hat{P}=\frac{P}{L_0},\qquad
\hat{s}=\frac{s}{L_0} .
\label{si:hats}
\end{equation}
Note that $A_i$, which fixes the length unit $L_0$, is in general distinct
from the preferred area $A_0$ appearing in the cell energy
Eq.~\eqref{si:Ecell} (Sec.~\ref{si:geometry}): we normalize lengths by the
\emph{initial} cell size and independently allow the preferred area to differ
from it, $A_0\neq A_i$, in order to impose an area-based contractile (or
expansive) bias. By construction $\hat A_i\equiv A_i/L_0^2=1$, while the
dimensionless preferred area $\hat A_0=A_0/A_i$ is a free control parameter
(Table~\ref{tab:params}).
Dividing Eq.~\eqref{si:eom_dim} through by $\gamma L_0/\tau = K_s^{e} L_0$
transforms the left-hand side into $d\hat{\mathbf{r}}_i/d\hat{t}$ and rescales
each force term as follows.

\paragraph{Area term.}
With $E_{\mathrm{area}}=\tfrac12 K_a(A-A_0)^2$ and $A=L_0^2\hat A$,
\begin{equation}
\frac{1}{K_s^{e} L_0}\!\left(-\frac{\partial E_{\mathrm{area}}}{\partial \mathbf{r}}\right)
=-\frac{K_a L_0^{2}}{K_s^{e}}\,(\hat{A}-\hat{A}_0)\,\frac{\partial \hat{A}}{\partial \hat{\mathbf{r}}}
\equiv-\hat{K}_a\,(\hat{A}-\hat{A}_0)\,\frac{\partial \hat{A}}{\partial \hat{\mathbf{r}}},
\qquad
\boxed{\;\hat{K}_a=\frac{K_a L_0^{2}}{K_s^{e}}\;}
\end{equation}
where $\hat{A}_0=A_0/L_0^{2}=A_0/A_i$ is the dimensionless preferred area
introduced above. It is \emph{not} fixed to unity by the choice of $L_0$
(only $\hat A_i\equiv1$ is): $\hat A_0<1$ corresponds to a preferred area
smaller than the initial cell size and produces the area-based contractile
bias used in this work (Table~\ref{tab:params}).

\paragraph{Perimeter term.}
With $E_{\mathrm{peri}}=\tfrac12 K_p(P-P_0)^2$ and $P=L_0\hat P$,
\begin{equation}
\frac{1}{K_s^{e} L_0}\!\left(-\frac{\partial E_{\mathrm{peri}}}{\partial \mathbf{r}}\right)
=-\frac{K_p}{K_s^{e}}\,(\hat{P}-\hat{P}_0)\,\frac{\partial \hat{P}}{\partial \hat{\mathbf{r}}}
\equiv-\hat{K}_p\,(\hat{P}-\hat{P}_0)\,\frac{\partial \hat{P}}{\partial \hat{\mathbf{r}}},
\qquad
\boxed{\;\hat{K}_p=\frac{K_p}{K_s^{e}}\;}
\end{equation}

\paragraph{Bending term.}
With $E_{\mathrm{bend}}=\tfrac12 K_b\sum_i|\mathbf{r}_{i+1}-2\mathbf{r}_i+\mathbf{r}_{i-1}|^2$,
\begin{equation}
\frac{1}{K_s^{e} L_0}\!\left(-\frac{\partial E_{\mathrm{bend}}}{\partial \mathbf{r}}\right)
=-\frac{\hat{K}_b}{2}\,\frac{\partial}{\partial \hat{\mathbf{r}}}
\sum_{i}\bigl|\hat{\mathbf{r}}_{i+1}-2\hat{\mathbf{r}}_i+\hat{\mathbf{r}}_{i-1}\bigr|^{2},
\qquad
\boxed{\;\hat{K}_b=\frac{K_b}{K_s^{e}}\;}
\end{equation}

\paragraph{Edge term.}
With $E_{\mathrm{edge}}=\tfrac12 K_{edge}\sum_{(i,j)}(s_{ij}-s^0_{ij})^2$,
\begin{equation}
\frac{1}{K_s^{e} L_0}\!\left(-\frac{\partial E_{\mathrm{edge}}}{\partial \mathbf{r}}\right)
=-\frac{\hat{K}_{edge}}{2}\,\frac{\partial}{\partial \hat{\mathbf{r}}}
\sum_{(i,j)}\bigl(\hat{s}_{ij}-\hat{s}^{0}_{ij}\bigr)^{2},
\qquad
\boxed{\;\hat{K}_{edge}=\frac{K_{edge}}{K_s^{e}}\;}
\end{equation}

\paragraph{Cell--ECM bond term.}
The linear bond force \eqref{si:couple} rescales as
\begin{equation}
\frac{1}{K_s^{e} L_0}\sum_{m}\Bigl[-K^{c\text{-}e}_{im}\bigl(\mathbf{r}_i-\mathbf{r}^{e}_{m}\bigr)\Bigr]
=-\sum_{m}\hat{K}^{c\text{-}e}_{im}\bigl(\hat{\mathbf{r}}_i-\hat{\mathbf{r}}^{e}_{m}\bigr),
\qquad
\boxed{\;\hat{K}^{c\text{-}e}=\frac{K^{c\text{-}e}}{K_s^{e}}\;}
\end{equation}
where the sum runs over the ECM nodes $m$ bound to vertex $i$.

\paragraph{Steric terms.}
The WCA and edge--edge forces rescale with the dimensionless energy scale
$\hat{\epsilon}=\epsilon/(K_s^{e} L_0^{2})$, steric diameter $\hat{\sigma}=\sigma/L_0$,
and edge-repulsion stiffness $\hat{k}_{\mathrm{rep}}=k_{\mathrm{rep}}/K_s^{e}$; we
denote the resulting dimensionless forces $\hat{\mathbf{F}}_i^{\mathrm{rep,vv}}$
and $\hat{\mathbf{F}}_i^{\mathrm{rep,edge}}$.

\paragraph{Final dimensionless equation of motion (cell vertices).}
Collecting all contributions, each cell vertex obeys
\begin{equation}
\begin{aligned}
\frac{d\hat{\mathbf{r}}_i}{d\hat{t}}
={}& -\hat{K}_a\,(\hat{A}-\hat{A}_0)\,\frac{\partial \hat{A}}{\partial \hat{\mathbf{r}}_i}
   -\hat{K}_p\,(\hat{P}-\hat{P}_0)\,\frac{\partial \hat{P}}{\partial \hat{\mathbf{r}}_i}
   -\frac{\hat{K}_b}{2}\,\frac{\partial}{\partial \hat{\mathbf{r}}_i}
     \sum_{i}\bigl|\hat{\mathbf{r}}_{i+1}-2\hat{\mathbf{r}}_i+\hat{\mathbf{r}}_{i-1}\bigr|^{2}\\
  &-\frac{\hat{K}_{edge}}{2}\,\frac{\partial}{\partial \hat{\mathbf{r}}_i}
     \sum_{(i,j)}\bigl(\hat{s}_{ij}-\hat{s}^{0}_{ij}\bigr)^{2}
   -\sum_{m}^{n_i}\hat{K}^{c\text{-}e}_{im}\bigl(\hat{\mathbf{r}}_i-\hat{\mathbf{r}}^{e}_{m}\bigr)
   +\hat{\mathbf{F}}_i^{\mathrm{rep,vv}}+\hat{\mathbf{F}}_i^{\mathrm{rep,edge}} ,
\end{aligned}
\label{si:eom_final}
\end{equation}
where $n_i$ is the number of active bonds at vertex $i$. This is the full form
of Eq.~(5) of the main text.

\paragraph{ECM nodes.}
Applying the same scaling to Eq.~\eqref{si:ecm_eom}, and taking the ECM drag
equal to the cell drag ($\gamma_e=\gamma$, so the two subsystems share the
relaxation time $\tau$), each ECM node obeys
\begin{equation}
\frac{d\hat{\mathbf{r}}^{e}_{\alpha}}{d\hat{t}}
= -\hat{K}^{e}_{s}\!\!\sum_{\beta\in\langle\alpha\rangle}\!
\bigl(|\hat{\mathbf{r}}^{e}_{\alpha}-\hat{\mathbf{r}}^{e}_{\beta}|-\hat s_e\bigr)\,
\hat{\mathbf{u}}^{e}_{\alpha\beta}
\;+\;\sum_{i}^{n_\alpha}\hat{K}^{c\text{-}e}_{i\alpha}\bigl(\hat{\mathbf{r}}_i-\hat{\mathbf{r}}^{e}_{\alpha}\bigr),
\qquad
\boxed{\;\hat{K}^{e}_{s}=\frac{K_s^{e}}{K_s^{e}}\;}
\label{si:ecm_final}
\end{equation}
where $\hat s_e=s_e/L_0\approx0.24$ is the ECM rest length and $n_\alpha$ is the
number of cell vertices bound to node $\alpha$.

The dynamics are therefore governed by the dimensionless stiffness ratios
$\hat{K}_a,\hat{K}_p,\hat{K}_b,\hat{K}_{edge},\hat{K}^{c\text{-}e},\hat{K}^{e}_{s}$
[Eq.~(6) of the main text], the steric parameters
$\hat{\epsilon},\hat{\sigma},\hat{k}_{\mathrm{rep}},\hat{r}_{\mathrm{cut}}$, the
adhesion parameters $\hat{d}_0,\hat{r}_c,\Delta \hat{t}_{\mathrm{bond}}$, the
dimensionless preferred area $\hat A_0=A_0/A_i$, and the two geometric control
parameters we scan: the aspect ratio, $\chi$ and the packing fraction, $\phi$.

\section{Initial configuration and simulation protocol}
\label{si:protocol}

\paragraph{Packing fraction.}
Simulations use a periodic box of nominal size $20\times20$ (in units of
$L_0$). The packing fraction is the total initial cell area divided by the
box area,
\begin{equation}
\phi=\frac{N A_i}{L_x L_y},
\label{si:pf}
\end{equation}
with $\hat A_i=1$. For a target $\phi$, the number of cells is set to
$N\approx\phi\cdot 20^2$, and the box is then adjusted slightly so that a
triangular lattice of $N$ sites fits the periodic boundaries and $\phi$
takes its target value exactly. The box sides stay between $19.2$ and
$21.6$, and $N$ ranges from $42$ at $\phi=0.1$ to $224$ at $\phi=0.55$.
$N$ and the box depend only on $\phi$, not on $\chi$.

\paragraph{Cell placement and initial orientation.}
Each cell starts as an 8-vertex ellipse of area $\hat A_i=1$ and aspect
ratio $\chi$, centered on a lattice site with a small random offset (up to
$\pm0.05\,a$ in each direction). Its long axis points at an angle drawn
uniformly from $[0,2\pi)$. If the new cell overlaps a cell already placed,
the offset and angle are redrawn. Without overlaps the orientations are
uniform; at high $\phi$ and large $\chi$ the redraws can bias them
slightly. Random sequential placement jams at intermediate
packing fractions, which is why we use a lattice. The initial area $A_i$
sets the length unit $L_0=\sqrt{A_i}$ (Sec.~\ref{si:nondim}); the
preferred area is set independently to $\hat A_0=0.75<\hat A_i$, which
imposes the area-based contractile bias described there. When no
overlap-free position is found, placement stops. This happens at high
$\phi$ and large $\chi$, and these
$(\phi,\chi)$ pairs are excluded (Sec.~\ref{sec:structure}). An initial
configuration at $\phi=0.45$ is shown in Fig.~\ref{fig:S3}(c).

\paragraph{Control-parameter sweep.}
We scan the aspect ratio $\chi\in[1.0,\,5.5]$ and the packing fraction
$\phi\in[0.10,\,0.55]$. For each $(\phi,\chi)$ pair the
system is evolved from its initial configuration for $1000\,\tau$, by
which time the structure no longer changes (kinetic arrest; main text).
Structural measures are computed from the final saved frame unless stated
otherwise (Sec.~\ref{sec:structure}).

\section{Numerical integration}
\label{si:numerics}

The coupled overdamped equations \eqref{si:eom_final} and \eqref{si:ecm_final}
are integrated with a fixed-step explicit (forward-Euler) scheme,
\begin{equation}
\hat{\mathbf{r}}_i(\hat{t}+\Delta\hat{t})
=\hat{\mathbf{r}}_i(\hat{t})
+\Delta\hat{t}\;\frac{d\hat{\mathbf{r}}_i}{d\hat{t}},
\qquad
\hat{\mathbf{r}}^{e}_{\alpha}(\hat{t}+\Delta\hat{t})
=\hat{\mathbf{r}}^{e}_{\alpha}(\hat{t})
+\Delta\hat{t}\;\frac{d\hat{\mathbf{r}}^{e}_{\alpha}}{d\hat{t}},
\label{si:euler}
\end{equation}
with a time step $\Delta\hat{t}$ small enough to resolve the stiffest force in
the system (the edge and steric springs) and to keep the integration stable.
Cell vertices and ECM nodes are advanced synchronously using forces evaluated
at the current configuration. At intervals $\Delta\hat{t}_{\mathrm{bond}}$ the
cell--ECM bonds are re-sampled according to Eq.~\eqref{si:bind}. The simulation
is run for $N_{\mathrm{steps}}=2\times10^5$ steps of
$\Delta\hat t=0.005$, i.e.\ $1000\,\tau$, and configurations are saved
every 50 steps. The steric forces are evaluated with cell lists of bin size
at least the interaction cutoff, rebuilt at every step.

\section{Model parameters}
\label{si:params}

Table~\ref{tab:params} lists all model parameters in the non-dimensional units
defined in Sec.~\ref{si:nondim}. Lengths are in units of $L_0=\sqrt{A_i}$, time
in units of $\tau=\gamma/K_s^{e}$, and stiffnesses relative to the reference
stiffness $K_s^{e}$ (set to unity).

\begin{table}[htbp]
\centering
\caption{Model parameters (non-dimensional units)}
\label{tab:params}
\begin{tabular}{@{}llc@{}}
\toprule
Symbol & Description & Value \\
\midrule
$N_v$ & Vertices per cell & $8$ \\
$\hat{A}_i$ & Initial cell area; sets the length unit $L_0=\sqrt{A_i}$ (fixed by construction) & $1.0$ \\
$\hat{A}_0$ & Preferred (target) cell area, $A_0/A_i$; $\hat A_0<1$ imposes an area-based contractile bias & 0.75 \\
$\hat{K}_a$ & Area-constraint stiffness, $K_a L_0^{2}/K_s^{e}$ & 5.0 \\
$\hat{K}_p$ & Perimeter-contractility stiffness, $K_p/K_s^{e}$ & 5.0 \\
$\hat{K}_b$ & Bending stiffness, $K_b/K_s^e$ & 5.0 \\
$\hat{K}_{edge}$ & Edge-spring stiffness, $K_{edge}/K_s^e$ & 5.0 \\
$\hat{K}^{c\text{-}e}$ & Cell--ECM bond stiffness, $K^{c\text{-}e}/K_s^{e}$ & 0.2 \\
$\hat{K}^{e}_{s}$ & ECM spring stiffness, $K_s^{e}/K_s^{e}$ & 1.0 \\
$N_e$ & ECM nodes (nominal $20\times20$ box) & 8000 \\
$\hat s_e$ & ECM rest length (lattice spacing) & 0.24 \\
$\hat{d}_0$ & Binding decay length, $d_0/L_0$ & 0.2 \\
$\hat{r}_c$ & Binding cutoff radius, $r_c/L_0$ & 1.0 \\
$\Delta\hat{t}_{\mathrm{bond}}$ & Bond-refresh interval (every 10 steps) & 0.05 \\
$\hat{\epsilon}$ & WCA energy scale, $\epsilon/(K_s^{e} L_0^{2})$ & 2.0 \\
$\hat{\sigma}$ & WCA steric diameter, $\sigma/L_0$ & 0.3 \\
$\hat F_{\max}$ & WCA force cap & 5.0 \\
$\hat{k}_{\mathrm{rep}}$ & Edge-repulsion stiffness, $k_{\mathrm{rep}}/K_s^{e}$ & 5.0 \\
$\hat{r}_{\mathrm{cut}}$ & Edge-repulsion cutoff, $r_{\mathrm{cut}}/L_0$ & 0.3 \\
$\Delta\hat{t}$ & Integration time step & 0.005 \\
$N_{\mathrm{steps}}$ & Total integration steps & 200000 \\
$N$ & Number of cells & $42$--$224$ (set by $\phi$) \\
$\chi$ & Cell aspect ratio (control parameter) & $1.0$--$5.5$ \\
$\phi$ & Packing fraction (control parameter) & $0.10$--$0.55$ \\
\bottomrule
\end{tabular}
\end{table}

\section{Structural analysis}
\label{sec:structure}
All structural quantities are computed from the cell outlines (8 vertices
per cell) in the periodic simulation box, with lengths in units of $L_0$.
Unless stated otherwise they refer to the final state and are averaged over
independent repeats (5 for chain and percolation statistics, 4 for the local
nematic order, 4 for the neighbor number); error bars are standard errors over
repeats. Packing fraction--aspect-ratio pairs at which the initial placement
could not reach the target density ($\phi \ge 0.45$ with $\chi > 4$, and
$\phi = 0.55$ with $\chi > 3$) are excluded.

\paragraph{Contacts and orientations.} Two cells $i$ and $j$ are in contact
if the minimum distance between their vertices is at most $d_c = 0.4$, or,
failing that, if the minimum distance between their edges is at most
$0.8\,d_c$. The orientation of a cell is the long axis $\hat{\mathbf n}_i$
of its inertia tensor, and $\Delta\theta_{ij} \in [0^\circ, 90^\circ]$ is
the angle between the long axes of a contacting pair. The mean number of
contacting neighbors per cell is $\langle z\rangle$ [Fig.~\ref{fig:S2}(b)].

\paragraph{Chains.} A contacting pair is linked if (i) $\Delta\theta_{ij} <
45^\circ$ and (ii) both long axes make an angle smaller than $30^\circ$ with
the center-to-center vector $\mathbf r_{ij}$, i.e., the cells are arranged
end to end rather than side by side. Chains are the connected components of
the resulting graph that contain at least three cells, and the
chain-participation fraction $f_{\mathrm{chain}}$ is the number of cells in
chains divided by the total number of cells.

\paragraph{Local nematic order.} The local order at position $\mathbf x$
is
\begin{equation}
  S(\mathbf x) = \left| \frac{\sum_j w_j(\mathbf x)\, e^{2\mathrm{i}\theta_j}}{\sum_j w_j(\mathbf x)}
  \right|, \qquad w_j(\mathbf x) = \exp\!\left(-\frac{|\mathbf x - \mathbf
  r_j|^2}{2\sigma^2}\right),
\end{equation}
where $\mathbf r_j$ and $\theta_j$ are the centroid and orientation angle
of cell $j$, and the sum runs over all cells and their periodic images.
Each cell thus contributes with a weight that falls off as a Gaussian of
its distance from $\mathbf x$. The width $\sigma = 2$ (in units of $L_0$)
is comparable to the length of a $\chi=3$ cell and to the typical
spacing between cells, so $S(\mathbf x)$ measures how well cells within
a few cell lengths of $\mathbf x$ are aligned: $S=1$ if they are all
parallel and is small if their orientations are random. We evaluate $S$ on a $240\times240$ grid; this is the
field shown in Fig.~2(a) of the main text. Its average over the box, $\langle S\rangle$, is shown in Fig.~2(d).

\paragraph{Percolation.} The contact network is analyzed in a $3\times3$
periodic supercell. A cluster percolates if it connects a cell with one of
its own periodic images (along $x$, $y$, or a diagonal), and
$P_{\mathrm{span}}$ is the fraction of cells belonging to percolating
clusters, averaged over the last five saved frames. The threshold $\phi_c$
is the packing fraction at which the repeat-averaged $P_{\mathrm{span}}$
crosses $1/2$, obtained by linear interpolation between grid points
($\Delta\phi = 0.05$).

\paragraph{Random-packing reference.} To isolate the contribution of the
matrix to $\phi_c$, we generate random sequential packings of hard cells
with no matrix and no dynamics. Each cell is the model's 8-vertex outline
for the given $\chi$, rescaled to the mean final cell area measured in the
simulations at that $\chi$; the box size and number of cells, $N =
\mathrm{round}(\phi L_x L_y)$, are those of the corresponding simulations.
Cells are inserted one at a time at uniformly random positions and
orientations and rejected if they overlap a previously placed cell. Every packing up to $\phi =
0.55$ could be completed. The packings are analyzed with exactly the
contact and percolation criteria above, with 20 packings per $(\phi,\chi)$,
giving $\phi_c^{\mathrm{rand}}$ in the inset of Fig.~2(c) of the main text.

\section{Gay--Berne effective model}
\label{sec:GB}
\paragraph{Potential.} Each cell is a rigid ellipse of unit area with
long axis $\hat{\mathbf u}_i$. Two cells separated by
$\mathbf r=r\hat{\mathbf r}$ interact through the generalized Gay--Berne
potential~\cite{gay1981modification}
\begin{equation}
U_{ij}=4\epsilon\left(\xi^{-12}-\xi^{-\beta}\right),\qquad
\xi=\frac{r-\sigma+\sigma_0}{\sigma_0},
\label{si:GB}
\end{equation}
with the contact distance
\begin{equation}
\sigma=\sigma_0\left[1-\frac{x}{2}\left(
\frac{(\hat{\mathbf r}\cdot\hat{\mathbf u}_i+\hat{\mathbf r}\cdot\hat{\mathbf u}_j)^2}{1+x\,\hat{\mathbf u}_i\cdot\hat{\mathbf u}_j}
+\frac{(\hat{\mathbf r}\cdot\hat{\mathbf u}_i-\hat{\mathbf r}\cdot\hat{\mathbf u}_j)^2}{1-x\,\hat{\mathbf u}_i\cdot\hat{\mathbf u}_j}
\right)\right]^{-1/2},\qquad x=\frac{\chi^2-1}{\chi^2+1},
\end{equation}
and the well depth $\epsilon=\epsilon_0\,\epsilon_1^{\nu}\,\epsilon_2^{\mu}$,
where $\epsilon_1=[1-x^2(\hat{\mathbf u}_i\cdot\hat{\mathbf u}_j)^2]^{-1/2}$
and $\epsilon_2$ has the form of $\sigma^{-2}/\sigma_0^{-2}$ with $x$
replaced by $x'=(1-R_e^{1/\mu})/(1+R_e^{1/\mu})$, $R_e$ being the ratio of
the end-to-end to the side-by-side well depth. We use $\epsilon_0=1$,
$\mu=2$, $\nu=1$, $\sigma_0=2/\sqrt{\pi\chi}$ (the minor axis of the
unit-area ellipse), and $R_e=1$ ($x'=0$, $\epsilon_2=1$). The original
potential has $\beta=6$; here $\beta$ is the only free parameter and is
varied from $1.5$ to $8$ in steps of $0.25$.
$\beta$ controls the shape of the potential, specifically the range of the
attraction relative to the repulsive core. 

\paragraph{Zero-temperature Monte Carlo.} The initial cell centers and
axes are taken from the initial frames of the matrix simulations
(centroid and principal axis of each 8-vertex outline). At each
iteration a randomly chosen cell is displaced by a Gaussian random vector
(standard deviation $0.1$ per component) and rotated by a Gaussian random
angle (standard deviation $0.1$\,rad); the move is accepted if it does
not increase the total energy. Each run consists of $2\times10^4$
iterations. For every $(\phi,\chi,\beta)$ we perform four independent
runs; within a run, all values of $\beta$ use the same sequence of
proposed moves, so that differences between neighboring $\beta$ are not
masked by move-sequence noise.

\paragraph{Structural comparison.} For the final configurations of both
models we compute (i) the isotropic center--center pair correlation
function $g(r)$ in bins of $0.1\ell$, where $\ell=2\sqrt{\chi/\pi}$ is the
major axis of the unit-area ellipse, and (ii) the distribution
$P(\Delta\theta)$ of the angle between the long axes of contacting cells in
$10^\circ$ bins, normalized by its isotropic value. For this comparison
both models are represented by 8-vertex outlines, and two cells are in
contact if their minimum vertex--vertex distance is below $0.4$; in both
models the distribution of this distance has a gap near $0.40$--$0.45$
that separates the first contact shell, and a cutoff of $0.45$ gives
essentially the same results. For each $(\phi,\chi,\beta)$ the loss is
\begin{equation}
\mathcal L(\beta)=\mathrm{RMSE}[g(r)]_{r\le2\ell}+\mathrm{RMSE}[P(\Delta\theta)],
\end{equation}
evaluated with the Gay--Berne histograms averaged over the four runs.

\paragraph{Best-fit exponent.} We evaluate the loss on a grid of $\beta$
from $1.5$ to $8$ in steps of $0.25$. Each grid value receives the weight
$w(\beta)=\exp[-(\mathcal L-\mathcal L_{\min})^2/2s^2]$, where $s$ is the
standard error of the loss over the four runs, averaged over $\beta$.
Normalizing the weights over the grid gives a discrete distribution
$P(\beta)$. Its cumulative sum, interpolated linearly between grid points,
gives the median $\beta^*$ and the quartiles; the bars in Figs.~4(d) and
S5(a) span the interquartile range. Because the grid is bounded, a loss
that keeps decreasing at $\beta=8$ places $\beta^*$ at the upper edge, and
$\beta^*$ is then only a lower bound. 

\paragraph{Master curve.} The line and band in Fig.~4(e) are obtained
from the distributions $P_k(\beta)$ of all cases $k$, each with reduced
density $(\rho\ell^2)_k$. We choose 200 equally spaced values of
$\rho\ell^2$ spanning the range of the cases. At each
value we form the combined distribution
\begin{equation}
M(\beta;\rho\ell^2)=\sum_k \exp\!\left[-\frac{\bigl(\rho\ell^2-(\rho\ell^2)_k\bigr)^2}{2(0.2)^2}\right]P_k(\beta),
\end{equation}
so that cases with nearby $\rho\ell^2$ contribute most. Because each
$P_k$ sums to one, every case carries the same weight before the
Gaussian factor. We then treat $M(\beta;\rho\ell^2)$ exactly as a single
$P(\beta)$: its cumulative sum over the $\beta$ grid, normalized and
interpolated linearly, gives the values of $\beta$ at which it reaches
$0.25$, $0.5$, and $0.75$. The line in Fig.~4(e) joins the medians, and
the band spans the quartiles. Because $M$ pools the distributions of
individual cases, the band shows the range in which a single case is
expected to lie, not the uncertainty of the mean curve. Round cells
($\chi=1$) are excluded.

\clearpage

\begin{figure*}[!t]
    \centering
    \includegraphics{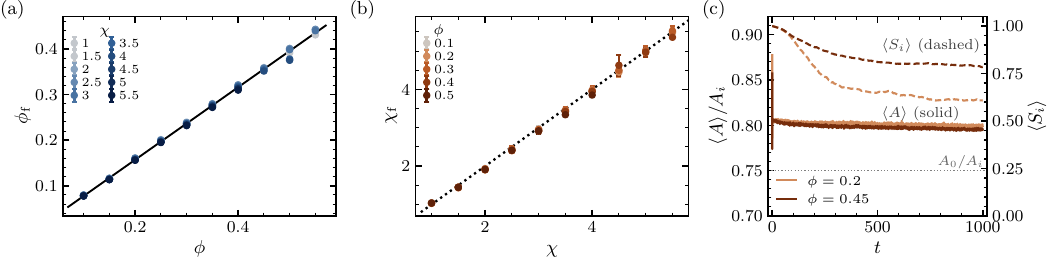}
    \caption{Cell area and shape relax quickly and are not altered by the
    self-assembly. (a)~Final versus initial packing fraction for all valid
    $(\phi,\chi)$ (colors: $\chi$; mean $\pm$ s.e.m.\ over four repeats);
    the line is the least-squares fit $\phi_{\mathrm f} = 0.80\,\phi$
    ($R^2 = 0.999$). (b)~Final versus intended aspect ratio for
    $\phi = 0.1$--$0.5$; dotted line: $\chi_{\mathrm f} = \chi$.
    (c)~Mean cell area (solid, left axis; one run per $\phi$) and mean
    local nematic order after a parallel initial alignment (dashed, right
    axis; one run per $\phi$) at $\chi = 3$ for $\phi = 0.2$ and $0.45$.
    The area relaxes within $t\lesssim\tau$ to a steady value above the
    preferred area $A_0$ (dotted), whereas the orientational order evolves
    over $\sim10^{2}\tau$. In (a) and (b), runs in which fewer than 95\% of
    the cells could be placed are excluded.}
    \label{fig:S1}
\end{figure*}

\begin{figure*}[!t]
    \centering
    \includegraphics{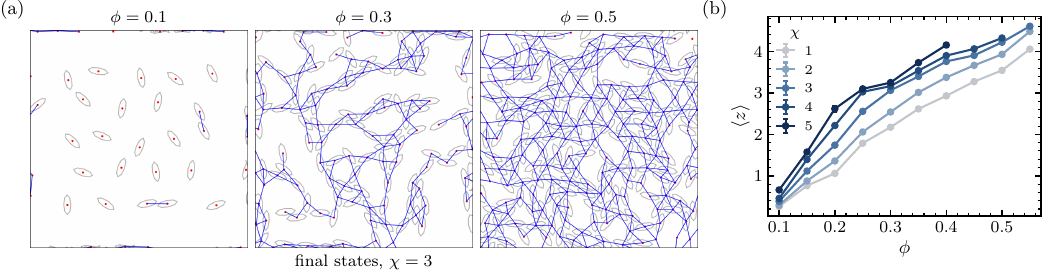}
    \caption{Contacts and percolation. (a)~Final configurations at
    $\chi = 3$ and $\phi = 0.1$, $0.3$, and $0.5$; lines connect the
    centers of contacting cells. (b)~Mean number of contacting neighbors
    $\langle z\rangle$ versus $\phi$ for $\chi = 1$--$5$ (four repeats).}
    \label{fig:S2}
\end{figure*}

\begin{figure*}[!t]
    \centering
    \includegraphics{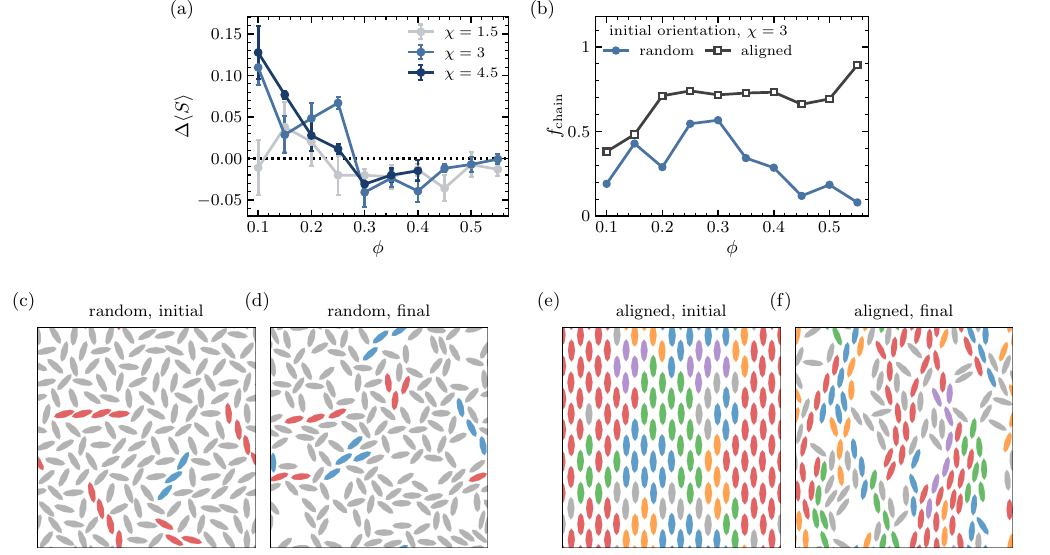}
    \caption{(a)~Change of the mean local nematic order between the
    initial (random) and final states, $\Delta\langle S\rangle =
    \langle S\rangle_{\mathrm{final}} - \langle
    S\rangle_{\mathrm{initial}}$, versus $\phi$ for $\chi = 1.5$, $3$,
    and $4.5$ (four repeats). (b)~Chain-participation fraction versus
    $\phi$ at $\chi = 3$ for random (circles) and parallel (squares)
    initial orientations (one repeat each). (c--f)~Initial and final
    configurations at $\phi = 0.45$ and $\chi = 3$ for random (c,~d) and
    parallel (e,~f) initial orientations. Colors mark chains, as in
    Fig.~2(a) of the main text; gray cells belong to no chain. Parallel
    seeding starts with most cells in chains, and many of these chains
    survive; random seeding forms few chains.}
    \label{fig:S3}
\end{figure*}

\begin{figure*}[!t]
    \centering
    \includegraphics{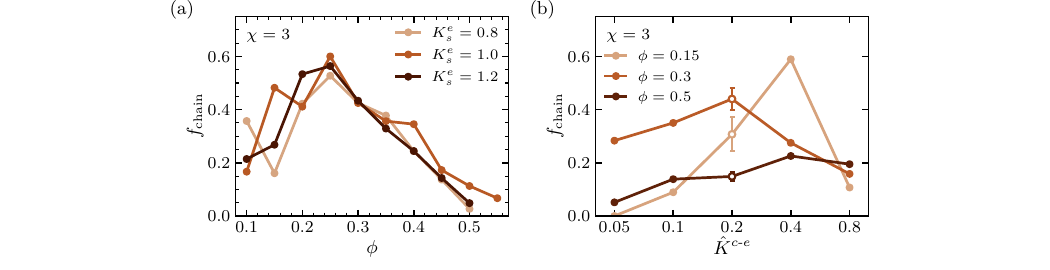}
    \caption{Robustness to the mechanical parameters. (a)~Chain-participation
    fraction versus $\phi$ at $\chi = 3$ for matrix spring stiffness
    $K_s^{e} = 0.8$, $1.0$ (reference), and $1.2$ ($K_s^{e} = 0.8$ and
    $1.2$: one run each). The maximum stays at $\phi_{\max} = 0.25$, and
    its height varies between $0.53$ and $0.60$.
    (b)~$f_{\mathrm{chain}}$ versus the cell--ECM bond stiffness
    $\hat K^{c\text{-}e}$ at $\chi = 3$ for $\phi = 0.15$, $0.3$, and $0.5$
    (one run each). Open symbols: reference $\hat K^{c\text{-}e} = 0.2$,
    mean and standard error over repeats. At low and intermediate $\phi$,
    $f_{\mathrm{chain}}$ peaks at intermediate stiffness; at high $\phi$,
    chains remain rare for every $\hat K^{c\text{-}e}$.}
    \label{fig:S4}
\end{figure*}

\begin{figure*}[!t]
    \centering
    \includegraphics{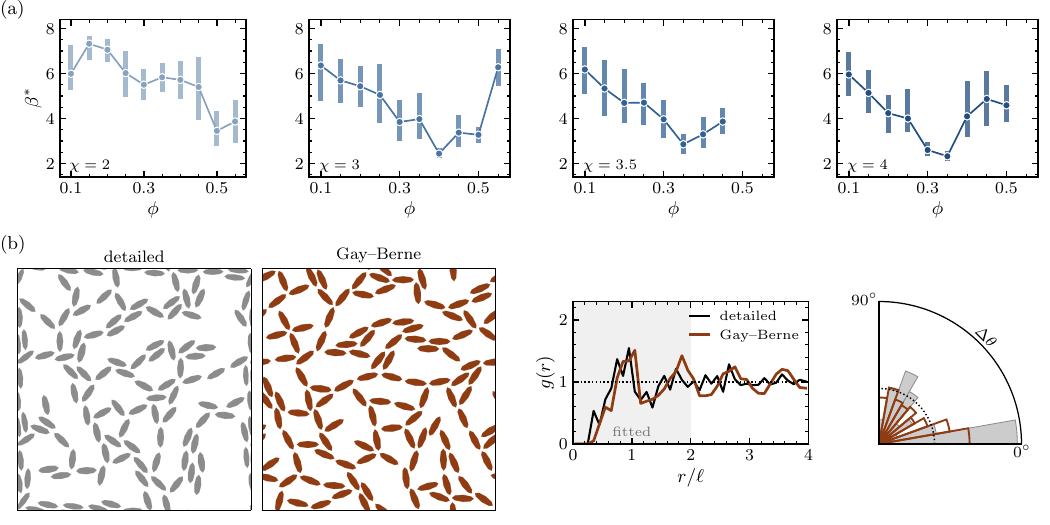}
    \caption{Gay--Berne effective model, additional cases. (a)~Best-fit
    $\beta^{*}$ (median and interquartile range of $P(\beta)$;
    Sec.~\ref{sec:GB}) versus $\phi$ for $\chi = 2$, $3$, $3.5$, and $4$.
    The minimum of $\beta^*$ moves to lower
    $\phi$ as $\chi$ increases, at nearly constant reduced density
    ($\rho\ell^2 \approx 1.5$--$1.8$ for $\chi = 2.5$--$4$); for $\chi = 2$
    the accessible densities show only the decrease. (b)~A weaker fit,
    $\phi = 0.30$ and $\chi = 3$: detailed simulation (gray) and Gay--Berne
    (best fit) configurations, pair correlation $g(r)$, and
    contact-angle distribution ($\chi^2 = 42.5$ for 26 bins).}
    \label{fig:S5}
\end{figure*}

\end{document}